%% file: main.tex
\documentclass[]{aa}  

\usepackage{graphicx}
\usepackage{txfonts}
\usepackage{lscape}             
\usepackage{placeins}           
                                
\usepackage[]{hyperref}
\usepackage[dvipsnames]{xcolor}
\usepackage{tikz}
\usetikzlibrary{arrows.meta}
\titlerunning{The \texttt{MARTINI} platform III}
\authorrunning{Vescovi et al.}
\newcommand{\ct}{$^{13}{\mathrm C}$}
\newcommand{\nf}{$^{14}{\mathrm N}$}

\newcommand{\can}{\({}^{13}\mathrm{C}(\mathrm{\alpha}, \mathrm{n}){}^{16}\mathrm{O}\)}
\newcommand{\nean}{\({}^{22}\mathrm{Ne}(\mathrm{\alpha}, \mathrm{n}){}^{25}\mathrm{Mg}\)}
\newcommand{\neag}{\({}^{22}\mathrm{Ne}(\mathrm{\alpha}, \mathrm{\gamma}){}^{26}\mathrm{Mg}\)}

\makeatletter
\let\linenumbers\relax
\makeatother
\begin{document}

   \title{The \texttt{MARTINI} platform
   III.\\ New constraints on the $s$-process in low-mass AGB progenitors of presolar SiC grains}



   \author{D. Vescovi\inst{1,2}
        \and N. Liu\inst{3}
        \and L. Piersanti\inst{1,2}
        \and S. Cristallo\inst{1,2}
        }

    \institute{INAF -- Osservatorio Astronomico d'Abruzzo, Via M. Maggini, 64100 Teramo, Italy\\
    \email{diego.vescovi@inaf.it}
    \and INFN -- Sezione di Perugia, Via A. Pascoli, 06123 Perugia, Italy
    \and Institute for Astrophysical Research, Boston University, Boston, 02215, USA
    }


 
  \abstract
  {Presolar mainstream (MS), Y, and Z SiC grains condensed in the winds of carbon-rich asymptotic giant branch (AGB) stars, preserving pristine $s$-process isotopic signatures. While Y and Z grains have traditionally been attributed to lower-metallicity progenitors based on Si and Ti isotopes, their heavy-element compositions challenge this view.}
  {We constrain the masses and metallicities of MS, Y, and Z grain progenitors using a homogeneous grid of AGB models and test whether the large $^{30}{\rm Si}$ excesses in Y and Z grains can be produced in situ.}
  {We computed magnetic AGB models of 2, 2.5, and 3~$M_\odot$ ($Z = 0.003\text{--}0.02$) with updated mass-loss and nuclear rates, comparing them to high-precision Si, Ti, Ni, Sr, Mo, and Ba grain data while accounting for solar contamination.}  
   {Models with peak pulse temperatures $T^{\rm TP}_{\rm max} \gtrsim 320$~MK activate the \nean~source, opening branchings along the Ni, Zr, Mo, and Cs chains at odds with grain data. In contrast, the heavy-element patterns of MS and Z grains are well reproduced by $2\text{--}2.5\,M_\odot$ models with $T^{\rm TP}_{\rm max} \lesssim 300$~MK ($Z \ge 0.006$), with MS grains favoring near-solar metallicities ($Z \approx 0.01\text{--}0.02$). The more anomalous compositions of Y grains require higher neutron exposures, naturally matched at $Z \approx 0.006$. Crucially, all models consistent with the heavy elements yield negligible $^{30}{\rm Si}$ production, far below the large excesses observed in Y and Z grains.}
   {MS and Z grains originate from similar progenitors ($2\text{--}2.5\,M_\odot$, $Z \approx 0.006\text{--}0.02$), with Y grains skewed toward the lower-metallicity end. In all of them, the \nean\ source operated only weakly. The large $^{30}$Si excesses of most Z grains, and likely some Y grains, were therefore not produced in their parent stars, but inherited from an additional $^{30}$Si-rich source that polluted their natal cloud. As such, they do not provide evidence of low-metallicity progenitors.} 

\maketitle
\section{Introduction}

Heavy elements, i.e., elements beyond Fe in the periodic table,  are primarily formed through neutron-capture processes. Analyzing the abundance patterns found in the solar system,~\citet{burbidge57} and~\citet{cameron57} identified two main nucleosynthesis pathways: the slow (s) neutron-capture process and the rapid (r) neutron-capture process. Despite the dominance of these processes~\citep{cowan21,lugaro23}, other mechanisms — such as the intermediate (i) neutron-capture process introduced by~\citet{cowan77} — have since been proposed to occur under specific astrophysical conditions~\citep[e.g.,][]{herwig11}.

The astrophysical sites of the main $s$-process are asymptotic giant branch (AGB) stars during the thermally pulsing (TP-AGB) phase, particularly those with low initial masses\footnote{The ``main component'' of the $s$-process was originally introduced to account for the solar-system abundances of $s$-process isotopes in the mass range $90 < A \leq 204$~\citep{gallino98}. It is now understood to arise predominantly from low-mass TP-AGB stars, where neutron production is mainly provided by the radiative burning of the $^{13}$C($\alpha,n$)$^{16}$O reaction~\citep{straniero95}.}. These stars are characterized by a degenerate C--O core, surrounded by H- and He-burning shells that operate alternately and are separated by a He-rich intershell region, and by an extended H-rich convective envelope~\citep{iben83,busso99,herwig05,straniero06,karakas14}.

Their surface luminosity is sustained for relatively long periods (interpulse phase) by the H-burning shell, which accumulates He. Therefore, over time, the intershell grows in mass and is compressed and heated until He burning ignites in a thermonuclear runaway at its base, known as a thermal pulse (TP). This causes convection within the intershell and expansion of the surrounding layers. Following each TP, this zone becomes radiative again, and the C--O core mass has increased due to the conversion of He into ${\rm ^{12}C}$ through the $3\alpha$ process at its boundary.

If the energy released during the TP is sufficiently high, after the quenching of the H-burning shell, the convective envelope can penetrate deep into the star and mix newly synthesized elements up to the surface. This event, known as the third dredge-up (TDU), progressively enriches the envelope with C, eventually leading to the formation of a carbon star with surface C/O $>1$~\citep[e.g.,][]{straniero23}, and other He-burning products. Afterward, H-burning resumes and a new interpulse phase begins. This cycle is repeated until the virtually complete erosion of the envelope due to an intense mass loss through stellar winds, and the star evolves off the AGB track towards the white dwarf cooling sequence.

The identification of the neutron sources operating in these stars has been guided by both stellar-evolution calculations and the observed surface abundances of low-mass AGB stars. In particular, abundances measured in \emph{intrinsic} AGB stars, which are currently undergoing nucleosynthesis and dredge-up, and in \emph{extrinsic} stars, whose surfaces were enriched by mass transfer from a former AGB companion, provided important constraints on the physical conditions required for the production of heavy $s$-process elements~\citep{gallino98,busso01}. These studies established that the \can~reaction acts as the main neutron source in low-mass AGB stars and that the \nean~reaction provides a secondary contribution that is particularly important for opening branching points along the $s$-process path~\citep{busso99,kappeler11}. Branching points refer to unstable nuclei at which neutron capture competes with $\beta$ decay. When the neutron-capture rate becomes comparable to or higher than the $\beta$-decay rate, the branching becomes open, and part of the flow bypasses the $\beta$-decay daughter, thereby altering the $s$-process production of the affected isotopes~\citep{gallino90,gallino98}.

The \can~reaction operates radiatively during the interpulse phase, when temperatures in the $^{13}$C pocket reach approximately $90$--$100$~MK, corresponding to energies of about $8$~keV. It provides a relatively low neutron density, typically of order $10^{7}$--$10^{8}\ {\rm cm}^{-3}$, but over a long timescale of several kyr~\citep{straniero95,cristallo18}. Owing to the resulting high neutron exposure, this source produces the bulk of the heavy $s$-process nuclei. By contrast, the \nean~reaction is activated at higher temperatures, during the convective TPs, and produces a much shorter but more intense neutron burst, with neutron densities reaching up to $\sim 10^{10}$--$10^{11}\ {\rm cm}^{-3}$ and characteristic energies of about $23$~keV~\citep{kappeler11,lugaro23}. Although this second neutron source generally contributes less to the overall $s$-process production in low-mass AGB stars due to its much lower neutron exposure, the higher neutron densities that it provides can significantly modify the nucleosynthesis flow by activating branching points. At each branching point, the relative importance of the two competing channels then depends on the local neutron density, temperature, and the relevant nuclear decay and capture rates, making the abundances of the isotopes affected by branchings particularly sensitive diagnostics of the physical conditions in the stellar interior~\citep[e.g.,][]{bisterzo15}.

Modern AGB stellar models broadly share the general nucleosynthesis framework described above, but quantitative predictions remain affected by a number of uncertainties. These arise from both the stellar physics and the underlying nuclear inputs. Among the former are the treatment of mass loss, convective boundaries, and mixing processes~\citep[e.g.,][]{herwig05}. Nuclear uncertainties include, among others, the reaction rates of the two neutron sources, the \can~\citep{cristallo18,ciani21,csedreki24} and the \nean~\citep{wiescher23,best25} reactions, as well as neutron-capture and radioactive decay rates along the $s$-process path~\citep[e.g.,][]{Cescutti2018MNRAS.478.4101C}.

Among these uncertainties, the formation and evolution of the $^{13}$C pocket remain among the most critical. The pocket is thought to develop through the partial mixing of a small amount of H from the bottom of the convective envelope into the adjacent C-rich, H-free He-intershell after a TDU episode. The resulting overlap between protons and abundant $^{12}$C allows the production of $^{13}$C through the chain ${}^{12}{\rm C}(\mathrm {p}, \gamma){}^{13}{\rm N}(e^+\nu){}^{13}{\rm C}$. The physical mechanism responsible for establishing the required H profile, however, is still uncertain. Several processes have been proposed, including convective overshoot~\citep{herwig97,straniero06,cristallo09}, internal gravity waves~\citep{denissenkov03,battino16}, rotation-induced instabilities~\citep{herwig03,siess04,piersanti13}, and magnetic buoyancy~\citep{trippella16,vescovi20}. Different assumptions about these mechanisms lead to substantial variations in the mass, shape, and $^{13}$C abundance of the pocket, and consequently in the neutron exposure and final $s$-process distribution~\citep{Davis2011PNAS..10819142D,Liu2014ApJ...788..163L,Liu2014ApJ...786...66L,Liu2015ApJ...803...12L,buntain17,Busso2021ApJ...908...55B}.\\
Presolar silicon carbide (SiC) grains recovered from primitive meteorites provide a powerful, high-precision complement to astronomical observations of AGB stars. Formed in the expanding, cooling outer envelopes of ancient AGB stars prior to the birth of the Solar System, these microscopic grains retain the isotopic signatures of their parent atmospheres~\citep[e.g.,][]{ZINNER2014181,LIU2025113}. Modern analytical techniques, such as resonance ionization mass spectrometry (RIMS) and nanoscale secondary ion mass spectrometry (NanoSIMS), allow isotopic ratios to be measured in individual grains with high precision~\citep{Liu2022Univ....8..362L}. These data serve as empirical benchmarks for testing and calibrating $s$-process nucleosynthesis models and for constraining stellar interior physics~\citep{Lugaro2003ApJ...593..486L,Liu2018ApJ...865..112L,palmerini21}. Among presolar SiC grains, the mainstream (MS), Y, and Z types account for $\sim$90\%, $\sim$3--6\%, and $\sim$3--6\% of the population, respectively~\citep[e.g.,][]{Hoppe1997ApJ...487L.101H,Amari2001ApJ...546..248A,Zinner2007GeCoA..71.4786Z}. Y grains are defined by $^{12}$C/$^{13}$C~$>100$, and Z grains by large $^{30}$Si excesses relative to the Si isotope correlation line defined by MS grains~\citep{Hoppe1997ApJ...487L.101H,Amari2001ApJ...546..248A}. These divisions are, however, somewhat arbitrary: clustering analyses of large SiC datasets separate MS, Y, and Z grains from other types of presolar SiC grains but fail to distinguish among the three groups~\citep{boujibar21,hystad22}. Y and Z grains have nonetheless long been attributed to AGB stars of lower metallicity than the parent stars of MS grains, mainly because of their lower $^{29}$Si/$^{28}$Si and $^{46,47}$Ti/$^{48}$Ti ratios and larger $^{30}$Si excesses~\citep{Hoppe1997ApJ...487L.101H,Amari2001ApJ...546..248A,Zinner2007GeCoA..71.4786Z,nguyen18}. This interpretation is difficult to reconcile with their heavy-element isotopic compositions~\citep{liu19,Liu2022EPJA...58..216L}. Their Sr and Ba isotope ratios can be explained by low-metallicity AGB models only if the parent stars had much less $^{13}$C than those of MS grains, which is inconsistent with observations of low-metallicity AGB stars~\citep[e.g.,][]{busso01}. Their Mo isotope ratios, which are similar to those of MS grains, argue against a low-metallicity origin altogether.

Building on the substantially expanded isotopic datasets for Y and Z grains obtained in recent years~\citep{liu19,Liu2022EPJA...58..216L,liu26ni} and on advances in AGB modeling, we reassess the debated origins of Y and Z grains by comparing them directly with MS grains using a consistent set of models. Our AGB magnetic models, computed with the FUll Network Stellar (FUNS) code, have been updated in both stellar physics and nuclear inputs and extended to a wider range of masses and metallicities with respect to those of~\citet{vescovi20}, allowing us to assess the similarities and differences in the masses and metallicities of the parent stars of the three grain types and to test whether the large $^{30}$Si excesses of Y and Z grains can be produced in situ.

The paper is structured as follows. 
In Sect.~\ref{sec:models_setting}, we outline the setup and updates to the input physics of our stellar models. In Sect.~\ref{sec:models_results}, we present the resulting stellar physics properties. 
In Sect.~\ref{sec:grain_data}, we describe the grain data used in this work, including the analytical techniques, the effects of contamination, and the selection of datasets.
In Sect.~\ref{sec:discussion}, we compare our model outcomes with the heavy-element data from MS, Y, and Z presolar SiC grains and discuss the key constraints derived for AGB progenitors. Finally, we summarize our conclusions in Sect.~\ref{sec:conclusions}.

\section{Stellar models: inputs and setup}\label{sec:models_setting}
The stellar models presented in this work have been computed with the FUNS evolutionary code. This code suite, described in detail by~\cite{straniero06} and later updated by~\cite{cristallo09,cristallo11,cristallo15,piersanti13,vescovi20,vescovi21a,Vescovi2022Univ....8...16V}, incorporates an extended nuclear reaction network including roughly 500 isotopes, from H to Bi, and over about 800 nuclear processes, all coupled with the standard set of one-dimensional hydrostatic equations that govern stellar structure. 
Changes specifically applied to the present calculations will be discussed in the following subsections.
In generating the grid of stellar models, we considered three initial masses (2, 2.5, and 3 $M_{\odot}$) and four metallicities ($Z = 0.003,0.006, 0.01, 0.02$). All models were computed assuming a solar-scaled composition reflecting the corresponding metallicity (but with solar isotopic compositions for all elements). They were evolved from the pre-main sequence to the AGB tip, when mass loss has reduced the H-rich envelope to $\sim$0.3--0.4~$M_\odot$, too thin for further TDU episodes.

In our stellar models, the formation of the \ct\ pocket is driven by magnetic mixing, following the framework outlined in~\cite{nucci14} and~\cite{vescovi20}. We assume that a toroidal magnetic field develops in the He-intershell and triggers magnetic buoyancy, inducing a downflow of H-rich material into the radiative layers. The transport is described by a velocity profile
\begin{equation}
v(r) = u_{\rm p}\left(\frac{r_{\rm p}}{r}\right)^{k+2} ,
\end{equation}
where $r_{\rm p}$ is the radius from which magnetic flux tubes start to rise, $u_{\rm p}$ is the effective starting buoyant velocity, and $k$ describes the local density gradient in the He-rich radiative layers, with $\rho(r) \propto r^k$ during the TDU.
In this framework, the starting radius $r_{\rm p}$ is set by the critical toroidal magnetic field strength $B_\varphi$ required for the onset of magnetic buoyancy instabilities~\citep[see][for details]{vescovi20}. Here, we adopt $B_\varphi = 5 \times 10^{4}$ G and $u_{\rm p} = 5 \times 10^{-5}$ cm s$^{-1}$.
The pockets resulting from such magnetic mixing are extended but characterized by modest \ct~concentrations, as protons are efficiently converted into \ct~while suppressing the local production of \nf. These characteristics have been shown to reproduce isotopic ratios measured in presolar MS SiC grains~\citep{vescovi20}, F enhancements in AGB stars~\citep{vescovi21a}, and Galactic trends of $s$-process elements in open clusters~\citep{magrini21}.

An additional exponentially decaying velocity profile at the convective boundary with the overshooting parameter set to $\beta = 0.025$ is adopted in our models to ensure convective penetration occurs and the formation of carbon stars at low bolometric magnitude in agreement with observations~\citep{guandalini13}. At the same time, this choice severely reduces the amount of material mixed into the intershell, making the related production of $s$-elements negligible without invoking other mechanisms for the formation of the \ct~pocket~\citep{vescovi20}.

\subsection{Nuclear reaction network}\label{subsec:rates}
The nuclear reaction network was updated with a few charged-particle and neutron-capture reaction rates. In particular, the main neutron source, the \can~reaction, is taken from the latest evaluation of direct cross-section measurements performed by the LUNA collaboration~\citep{ciani21}. The \nean~and \neag~reaction rates are taken from the evaluation by~\cite{adsley21} of direct measurements only. This choice is motivated by recent direct experimental studies suggesting that the \nean~resonance strength at 830 keV is approximately a factor of three larger than for the \neag~reaction~\citep{wiescher23,shahina24}, thus confirming previous direct studies. Other newly adopted neutron-capture reaction rates are listed in Table~\ref{tab:rates}. Finally, revised $\beta^-$-decay rates of $^{134}$Cs ($t_{1/2} = 2.1$~yr) and $^{135}$Cs ($t_{1/2} = 2.3$~Myr) are taken from~\cite{taioli22}, while the $\beta^-$-decay rate of $^{205}$Tl and the electron-capture rate of $^{205}$Pb ($t_{1/2} = 17$~Myr) are from~\citet{leckenby24}.
\begin{table}[!t]
\caption{Neutron-capture reaction rates used in our computations.}
\label{tab:rates}
\centering
\begin{tabular}{cccc}
\hline \hline
Reaction & Reference & Reaction & Reference \\
\hline
${}^{14}{\rm N}(\mathrm{n},\mathrm{p}){}^{14}{\rm C}$ & 1 & ${}^{94}{\rm Mo}(\mathrm{n},\mathrm{\gamma}){}^{95}{\rm Mo}$ & 14 \\
${}^{16}{\rm O}(\mathrm{n},\mathrm{\gamma}){}^{17}{\rm O}$ & 2 & ${}^{95}{\rm Mo}(\mathrm{n},\mathrm{\gamma}){}^{96}{\rm Mo}$ & 15 \\
${}^{17}{\rm O}(\mathrm{n},\mathrm{\alpha})){}^{14}{\rm C}$ & 3 & ${}^{96}{\rm Mo}(\mathrm{n},\mathrm{\gamma}){}^{97}{\rm Mo}$ & 14 \\
${}^{26}{\rm Al}(\mathrm{n},\mathrm{p}){}^{26}{\rm Mg}$ & 4 & ${}^{97}{\rm Mo}(\mathrm{n},\mathrm{\gamma}){}^{98}{\rm Mo}$ & 14 \\
${}^{26}{\rm Al}(\mathrm{n},\mathrm{\alpha})){}^{23}{\rm Na}$ & 4 & ${}^{98}{\rm Mo}(\mathrm{n},\mathrm{\gamma}){}^{99}{\rm Mo}$ & 14 \\
${}^{70}{\rm Ge}(\mathrm{n},\mathrm{\gamma}){}^{71}{\rm Ge}$ & 5 & ${}^{100}{\rm Mo}(\mathrm{n},\mathrm{\gamma}){}^{101}{\rm Mo}$ & 14 \\
${}^{72}{\rm Ge}(\mathrm{n},\mathrm{\gamma}){}^{73}{\rm Ge}$ & 6 & ${}^{140}{\rm Ce}(\mathrm{n},\mathrm{\gamma}){}^{141}{\rm Ce}$ & 16 \\
${}^{73}{\rm Ge}(\mathrm{n},\mathrm{\gamma}){}^{74}{\rm Ge}$ & 7 & ${}^{202}{\rm Hg}(\mathrm{n},\mathrm{\gamma}){}^{203}{\rm Hg}$ & 17 \\
${}^{74}{\rm Ge}(\mathrm{n},\mathrm{\gamma}){}^{75}{\rm Ge}$ & 8 & ${}^{203}{\rm Hg}(\mathrm{n},\mathrm{\gamma}){}^{204}{\rm Hg}$ & 17 \\
${}^{76}{\rm Ge}(\mathrm{n},\mathrm{\gamma}){}^{77}{\rm Ge}$ & 9 & ${}^{204}{\rm Hg}(\mathrm{n},\mathrm{\gamma}){}^{205}{\rm Hg}$ & 17 \\
${}^{77}{\rm Se}(\mathrm{n},\mathrm{\gamma}){}^{78}{\rm Se}$ & 10 & ${}^{203}{\rm Tl}(\mathrm{n},\mathrm{\gamma}){}^{204}{\rm Tl}$ & 17 \\
${}^{78}{\rm Se}(\mathrm{n},\mathrm{\gamma}){}^{79}{\rm Se}$ & 11 & ${}^{204}{\rm Tl}(\mathrm{n},\mathrm{\gamma}){}^{205}{\rm Tl}$ & 17 \\
${}^{89}{\rm Y}(\mathrm{n},\mathrm{\gamma}){}^{90}{\rm Y}$ & 12 & ${}^{205}{\rm Tl}(\mathrm{n},\mathrm{\gamma}){}^{206}{\rm Tl}$ & 17 \\
${}^{92}{\rm Zr}(\mathrm{n},\mathrm{\gamma}){}^{93}{\rm Zr}$ & 13 & ${}^{204}{\rm Pb}(\mathrm{n},\mathrm{\gamma}){}^{205}{\rm Pb}$ & 17 \\
${}^{92}{\rm Mo}(\mathrm{n},\mathrm{\gamma}){}^{93}{\rm Mo}$ & 14 & ${}^{205}{\rm Pb}(\mathrm{n},\mathrm{\gamma}){}^{206}{\rm Pb}$ & 17 \\
${}^{94}{\rm Mo}(\mathrm{n},\mathrm{\gamma}){}^{95}{\rm Mo}$ & 14 & ${}^{206}{\rm Pb}(\mathrm{n},\mathrm{\gamma}){}^{207}{\rm Pb}$ & 17 \\
\hline
\end{tabular}
 \tablebib{(1)~\citet{torres-sanchez23}; (2)~\citet{nagai20}; (3)~\citet{guardo24}; (4)~\citet{battino23}; (5)~\citet{gawlik19}; (6)~\citet{dietz21}; (7)~\citet{lederer-woods19}; (8)~\citet{lederer-woods22}; (9)~\citet{gawlik-ramiega21}; (10)~\citet{sosnin23}; (11)~\citet{sosnin24}; (12)~\citet{tagliente24}; (13)~\citet{tagliente22}; (14)~\citet{endf8}; (15)~\citet{koehler22}; (16)~\citet{amaducci24}; (17)~\citet{leckenby24}.
 }
\end{table}
\subsection{Chemical mixture and opacities}\label{subsec:mixture}
For this work, we constructed the solar heavy-element mixture from the protosolar elemental abundances of~\citet{lodders21}, rescaled to the astronomical scale following~\citet{magg22}, while adopting the~\citet{magg22} values for C, N, O, Ne, and Ar. The corresponding isotopic distribution was then derived using the isotopic fractions of~\citet{lodders21}.

Coherent radiative opacities were obtained via the web tool provided by the OPAL group~\citep{iglesias96} for the high-temperature regime (log $T$ [K] $> 4.0$), while for the low-temperature regime, we make use of the ÆSOPUS 2.0 tool~\citep{marigo22}, which includes both atomic and molecular opacity sources in the opacity computation. Conductive opacities are included according to the prescription given by~\cite{cassisi21}. Arbitrary enhancements of C and N were considered in producing all the opacity tables, making them well suited to account for changes in the chemical composition of the stellar envelope due to the occurrence of recurrent TDU episodes~\citep{cristallo07,ventura09}.

With this setup, an up-to-date standard solar model was produced~\citep{piersanti07,vescovi19}, from which a mixing length parameter of $\alpha_{\rm MLT} = 1.92$ is obtained. Accordingly, the predicted initial solar He and metal abundances are $Y_{\odot}=0.2765$ and $Z_{\odot}=0.0185$, respectively. With such values and assuming a primordial He abundance $Y_{\rm p} = 0.2472$~\citep{pitrou21}, a He-enrichment ratio $\Delta Y / \Delta Z = 1.584$ is obtained. This value is used to set the initial He content of our grid of models through the linear relation
\begin{equation}
    Y = Y_{\rm p} + Z \times \frac{\Delta Y}{\Delta Z} \, .
\end{equation}

\subsection{Mass loss}\label{subsec:mass_loss}
Mass loss in AGB stars may be inferred from infrared observations or from the analysis of molecular CO rotational lines. Despite rapid progress in infrared astronomy, which has considerably enhanced our understanding of this process~\citep{hofner18}, there is no universally accepted prescription to describe mass loss in stellar evolution calculations~\citep{decin21}.

AGB stars are long-period variables, and this variability suggests a useful empirical relation between pulsation period and mass-loss rate~\citep[e.g.,][]{vassiliadis93,whitelock03,groenewegen18}. These studies show that mass-loss rates for Mira-type variables remain relatively modest ($\lesssim$ a few $10^{-7} M_{\odot}$~yr$^{-1}$) for $P \lesssim 300$ days, but rise steeply up to $P \sim 800$ days, with the logarithm of the mass-loss rate correlating linearly with the period and reaching up to a few $10^{-5} M_{\odot}$~yr$^{-1}$ at longer periods~\citep[e.g.,][]{vassiliadis93,de_beck10,decin19}. This behavior is consistent with the accepted picture of stronger radiation pressure on dust at higher luminosities~\citep{decin21}. The sharp increase in mass loss at $P \approx 300$ days coincides with the onset of fundamental-mode pulsations, corroborating the central role of stellar pulsations in shaping AGB winds~\citep{wood15,mcdonald16,mcdonald19}.

For the pre-AGB evolution, we adopt Reimers' mass-loss prescription with an efficiency parameter of $\eta = 0.25$, calibrated against asteroseismic, spectroscopic, and astrometric constraints for red giant branch (RGB) stars~\citep{miglio21}.

\begin{figure}[!t]
  \resizebox{\hsize}{!}{\includegraphics{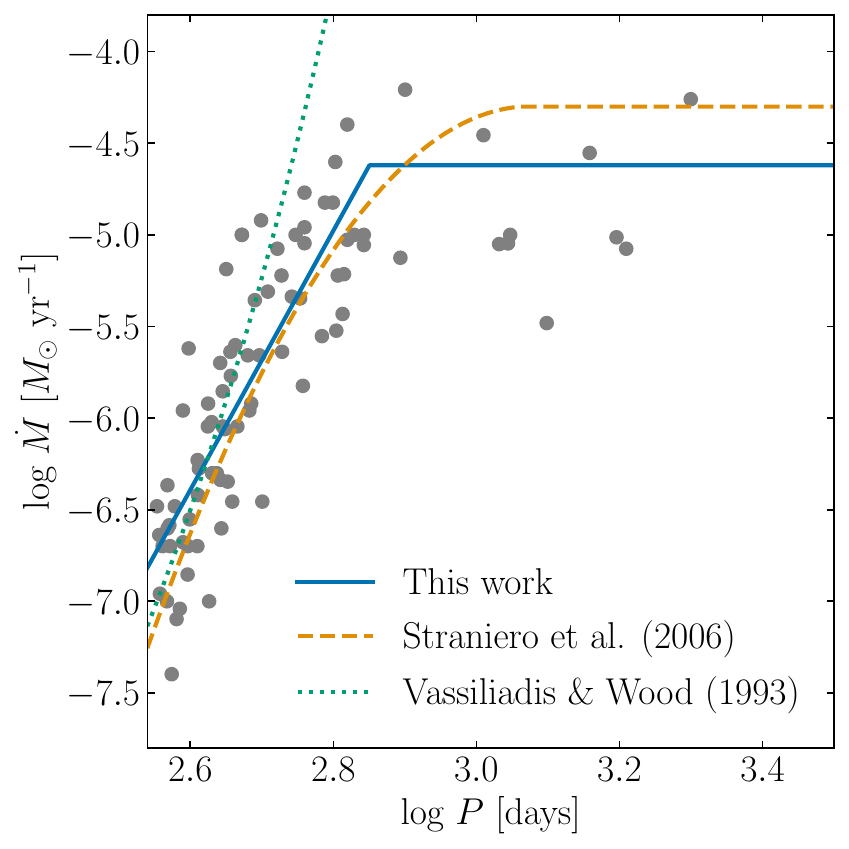}}
  \caption{Mass-loss rate as a function of pulsation period for our AGB sample. Mass-loss rates are taken from~\cite{schoier01,olofsson02,gonzalez_delgado02,ramstedt_09,de_beck10,schoier13,danilovich15,groenewegen16}, and pulsation periods are adopted from GCVS5.1~\citep{gcvs5p1} or original references. Lines illustrate different mass-loss prescriptions.}
  \label{fig:mdot}
\end{figure}

To describe the TP-AGB phase, we revise the empirical period–mass-loss relation used in~\citet{straniero06} by fitting an updated dataset of pulsation periods and mass-loss rates derived from CO line modeling for O- and C-rich AGB stars (Fig.~\ref{fig:mdot}):
\begin{equation}\label{mdot}
   \log \dot M = \min \left( 7.08 \cdot \log P - 24.80,\; -4.62 \right) .
\end{equation}

As shown in Fig.~\ref{fig:mdot}, Eq.~(\ref{mdot}) yields a slightly higher mass-loss rate than the fit by~\citet{straniero06} for short-to-intermediate periods ($\log P \lesssim 2.9$), whereas the older relation saturates at a higher value. By contrast, the formula from~\citet{vassiliadis93} exhibits a steeper slope of $\log \dot M$ against $\log P$. While the~\citet{vassiliadis93} relation is theoretically capped by a radiation-pressure-driven limit that is dependent on stellar luminosity, our formulation employs an empirical ceiling of $\log \dot M = -4.62$.

Following the approach of~\citet{vassiliadis93}, we combine Eq.~(\ref{mdot}) with theoretical pulsation periods to establish a semi-empirical mass-loss rate during the AGB. In our calculations, this formulation is applied whenever it exceeds the Reimers rate. Unlike previous FUNS models~\citep[e.g.,][]{cristallo11,Vescovi2022Univ....8...16V}, which evaluated pulsation periods through empirical $M_K$--$P$ relations~\citep{whitelock03} and effective-temperature-dependent bolometric corrections~\citep{Abia2020A&A...633A.135A}, we now adopt the theoretical non-linear period–mass–radius relation from~\citet{trabucchi21}. This choice is motivated by the fact that it aligns more closely with fundamental-mode period–luminosity sequences in the Magellanic Clouds. Since non-linear models yield systematically shorter periods at a given radius and luminosity compared to linear or empirical relations, stars must reach higher luminosities before entering the high mass-loss regime. Consequently, this update shifts the onset of intense mass loss toward later evolutionary stages.

\section{Stellar models: results}\label{sec:models_results}

Compared to previous magnetic FUNS models~\citep{vescovi20,vescovi21a}, our new calculations exhibit similar properties during pre-AGB evolution, with discrepancies generally below 10\%. These small variations stem primarily from two updates in input physics: the reduction of the Reimers mass-loss efficiency parameter ($\eta = 0.25$ vs. $0.4$), which slightly decreases total mass loss on the RGB, and updated conductive opacities~\citep[see][]{cassisi21}, which are lower in the partial electron-degeneracy regime. The reduced opacity leads to a slightly larger He-core mass at He ignition at the RGB tip, resulting in a modest increase in the H-exhausted core mass ($M_{\rm H}$) at the first TP. 
For instance, in a $2 \, M_\odot$, $Z = 0.01$ model, $M_{\rm H}$ at the first TP increases from $0.521\,M_\odot$ in older models to $0.530\,M_\odot$in the new ones.

During the TP-AGB phase, structural and nucleosynthetic differences become more pronounced. Delayed superwind mass loss extends the AGB lifetime and allows stars to undergo additional TPs. As a result, $M_{\rm H}$ grows larger over successive pulses, increasing the maximum temperature at the base of the convective pulse ($T^{\rm TP}_{\rm max}$). Combined with updated direct reaction rates for \nean, this enhances the high-density neutron burst at peak pulse temperatures. Conversely, updates to the \can~rate have a smaller impact, primarily affecting cool, low-mass models where the first $^{13}$C pockets may not burn completely during the interpulse phase~\citep{cristallo18,ciani21}.

To disentangle the structural and nucleosynthetic impact of the revised mass-loss prescription and the updated \nean~rate, we computed test grids for $2 \, M_\odot$ ($Z = 0.01$) and $2.5 \, M_\odot$ ($Z = 0.006$). We compare four distinct configurations:
\begin{enumerate}
    \item \textit{Ref}: Baseline model using the mass-loss scheme from~\citet{straniero06} and~\citet{whitelock03}, combined with indirect \nean~rate~\citep{adsley21}.
    \item \textit{New-ML}: Updated mass-loss prescription (Sect.~\ref{subsec:mass_loss}) with indirect \nean~rate.
    \item \textit{New-Ne22}: Baseline mass loss combined with updated direct \nean~rate (Sect.~\ref{subsec:rates}).
    \item \textit{New}: Combined implementation of both revised mass loss and direct \nean~rate.
\end{enumerate}

The structural and nucleosynthetic consequences of these updates depend strongly on the initial stellar mass.

\begin{figure}[!t]
  \resizebox{\hsize}{!}{\includegraphics{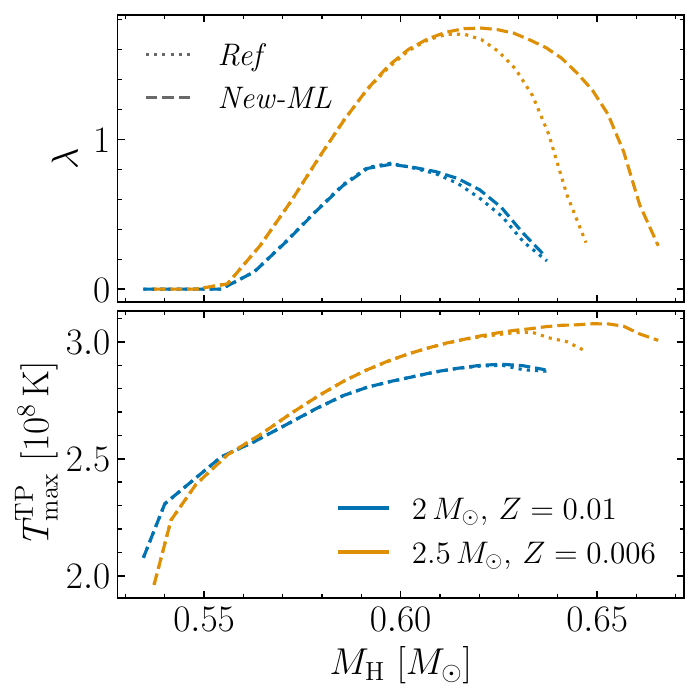}}
  \caption{TDU efficiency $\lambda$ (top panel) and maximum temperature at the base of the pulse convective zone $T^{\rm TP}_{\rm max}$ in units of $10^8\,\mathrm{K}$ (bottom panel) as a function of the H-exhausted core mass $M_{\rm H}$. Blue lines represent the $2 \, M_\odot$ ($Z=0.01$) models, while orange lines denote the $2.5 \, M_\odot$ ($Z=0.006$) models. Dashed lines correspond to the \textit{New-ML} prescription, whereas dotted lines show the \textit{Ref} cases.}
  \label{fig:lambda_tmax}
\end{figure}
For the $2.5 \, M_\odot$, $Z = 0.006$ models, the adoption of the \textit{New-ML} prescription is particularly impactful. As illustrated in Fig.~\ref{fig:lambda_tmax}, the extra TPs allow $M_{\rm H}$ to reach substantially higher final values, driving $T^{\rm TP}_{\rm max}$ above $3 \times 10^8$~K. The larger core mass and higher pulse energy maintain a high TDU efficiency ($\lambda$) over more pulses, as a substantial envelope mass is retained into late AGB stages.

\begin{figure}[!t]
  \resizebox{\hsize}{!}{\includegraphics{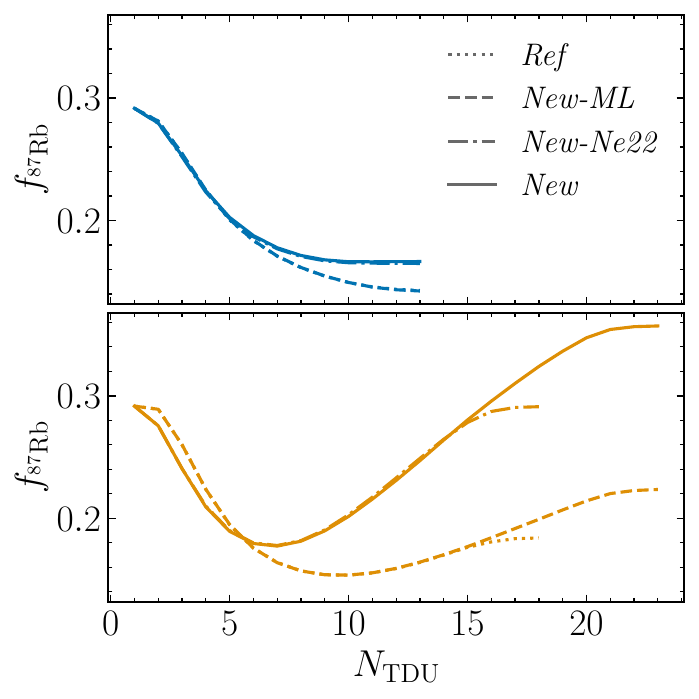}}
  \caption{Evolution of the surface isotopic fraction $f_{^{87}{\rm Rb}}$ as a function of the number of TDU episodes ($N_{\rm TDU}$) for $2 \, M_\odot$ ($Z=0.01$, top panel) and $2.5 \, M_\odot$ ($Z=0.006$, bottom panel) models. Blue lines correspond to $2 \, M_\odot$ models, while orange lines denote $2.5 \, M_\odot$ models. Line styles and markers indicate the different set of prescriptions: \textit{Ref} (dotted), \textit{New-ML} (dashed), \textit{New-Ne22} (dot-dashed), and \textit{New} (solid).}
  \label{fig:rb_fraction}
\end{figure}
These high temperatures efficiently activate the \nean~neutron source, generating high peak neutron densities that open key branchings along the $s$-process path, such as those at $^{85}$Kr ($t_{1/2} = 10.7$~yr) and $^{86}$Rb ($t_{1/2} = 18.6$~d). The isotopic fraction of Rb, $f_{^{87}{\rm Rb}} = n(^{87}{\rm Rb}) / [n(^{85}{\rm Rb})+n(^{87}{\rm Rb})]$, where $^{87}$Rb ($t_{1/2} \approx 50$~Gyr) is effectively stable on AGB timescales, serves as a clear diagnostic of peak neutron density during pulses. In the $2.5 \, M_\odot$ models, high neutron densities push $f_{^{87}{\rm Rb}}$ to prominent values. As shown in Fig.~\ref{fig:rb_fraction}, both updates independently increase $f_{^{87}{\rm Rb}}$: \textit{New-ML} enhances $T^{\rm TP}_{\rm max}$ via core growth, while \textit{New-Ne22} increases the neutron yield per pulse. When combined in the \textit{New} model, these effects reinforce each other, producing the highest $f_{^{87}{\rm Rb}}$ values, which can exceed the solar ratio.

Conversely, for the $2 \, M_\odot$, $Z = 0.01$ models, structural updates induce minimal variations. In all $2 \, M_\odot$ cases, $T^{\rm TP}_{\rm max}$ remains below the threshold for efficient \nean~activation, leaving $^{13}$C$(\alpha,n)^{16}$O as the dominant neutron source. Because neutron densities generated during interpulse radiative phases remain low, the $^{85}$Kr and $^{86}$Rb branchings remain closed. Rubidium production is dominated by $^{85}$Rb, keeping $f_{^{87}{\rm Rb}}$ sub-solar regardless of variations to mass loss or \nean~rates (Fig.~\ref{fig:rb_fraction}).

\begin{table}[!t]
\centering
\caption{Main properties of the AGB stellar models considered in this work. The table lists the initial stellar mass ($M$), initial metallicity ($Z$), initial He abundance ($Y$), H-exhausted core mass at the TP of maximum temperature $M_{\rm H}(T^{\rm TP}_{\rm max})$, maximum temperature reached at the base of the convective TP ($T^{\rm TP}_{\rm max}$), and the TP number ($N_{\rm TP}$) corresponding to $T^{\rm TP}_{\rm max}$.}
\label{tab:stellar_models}
\begin{tabular}{cccccc}
\hline \hline
$M$ & $Z$ & $Y$ & $M_{\rm H}(T^{\rm TP}_{\rm max})$ & $T^{\rm TP}_{\rm max}$ & $N_{\rm TP}$ \\
$\left[M_\odot\right]$ & & & [$M_\odot$] & [MK] & \\
\hline
2 & 0.02  & 0.279 & 0.630 & 286 & 17 \\
2 & 0.01  & 0.263 & 0.626 & 291 & 16 \\
2 & 0.006 & 0.257 & 0.632 & 294 & 16 \\
2 & 0.003 & 0.252 & 0.640 & 298 & 17 \\
\hline
2.5 & 0.02  & 0.279 & 0.640 & 297 & 24 \\
2.5 & 0.01  & 0.263 & 0.642 & 302 & 24 \\
2.5 & 0.006 & 0.257 & 0.647 & 308 & 20 \\
2.5 & 0.003 & 0.252 & 0.666 & 321 & 20 \\
\hline
3 & 0.02  & 0.279 & 0.669 & 309 & 28 \\
3 & 0.01  & 0.263 & 0.675 & 321 & 23 \\
3 & 0.006 & 0.257 & 0.706 & 336 & 22 \\
3 & 0.003 & 0.252 & 0.748 & 351 & 23 \\
\hline
\end{tabular}
\end{table}
Table~\ref{tab:stellar_models} summarizes $T^{\rm TP}_{\rm max}$ for each model in our grid, together with the corresponding TP number ($N_{\rm TP}$) and $M_{\rm H}$ at that TP. As expected, $T^{\rm TP}_{\rm max}$ systematically increases with initial mass and decreases with metallicity, following the increase of $M_{\rm H}$ \citep{Karakas2010MNRAS.403.1413K,Ventura2013MNRAS.431.3642V,cristallo15}.

Consequently, in all $2 \, M_\odot$ models as well as the $2.5 \, M_\odot$ cases at solar and near-solar metallicities ($Z \ge 0.01$), peak temperatures remain below $\approx 300$~MK, keeping the \nean~reaction largely inactive. As initial mass increases and metallicity decreases, $T^{\rm TP}_{\rm max}$ progressively rises across the grid, spanning from $\sim 310$~MK ($2.5 \, M_\odot, Z = 0.006$) up to a maximum of $\sim 350$~MK ($3 \, M_\odot, Z = 0.003$). This temperature gradient drives a gradual transition toward stronger activation of the $^{22}{\rm Ne}$ source, which becomes increasingly important in more massive and metal-poor stars (see Sect.~\ref{sec:discussion}).

\section{Grain data}\label{sec:grain_data}
%
\subsection{Analytical techniques}\label{subsec:techniques}
The isotopic data considered in this work were obtained with two complementary techniques. NanoSIMS sputters the sample with a focused primary ion beam and analyzes the ejected secondary ions. In imaging mode, it maps isotope ratios across individual grains with a spatial resolution of $\sim$100~nm. NanoSIMS is well suited to measuring the isotopes of C, N, Si, and Ti in SiC grains and, with a sufficiently intense O$^-$ primary beam, those of Ni~\citep{liu26ni}. For heavy trace elements such as Sr, Mo, and Ba, however, isobaric interferences from neighboring elements and molecular ions, combined with low useful yields, prevent reliable isotope ratios from being obtained with NanoSIMS. RIMS overcomes these limitations by using tunable lasers to selectively ionize atoms of the elements of interest, which suppresses isobaric interferences and provides high useful yields~\citep[e.g.,][]{stephan16}. RIMS has therefore provided all the Sr, Mo, and Ba isotopic data discussed in this work. Unlike NanoSIMS, however, RIMS has no imaging capability. Its laser spot ($\sim$1~$\mu$m) is comparable to the grain size, so each analysis integrates the signal from the entire grain, including its surface.

\subsection{Contamination and its mitigation}\label{subsec:contamination}
Contamination is a major concern for trace elements in presolar SiC grains, because their intrinsic concentrations are low and solar system material on grain surfaces can dominate the measured signal. Among the elements considered here, Si and Ti are not affected by contamination~\citep{liu21}, whereas Fe, Ni, Sr, Ba, and Mo are. Iron in SiC grains is dominated by contamination, in line with the Fe isotopic anomalies smaller than predicted by AGB models observed by~\citet{Trappitsch2018GeCoA.221...87T}; we therefore do not consider Fe isotopes here. In contrast to Fe, most grains retain significant intrinsic Ni, Sr, Ba, and Mo signals, which are affected by contamination to varying degrees~\citep{Liu2014ApJ...786...66L,Liu2015ApJ...803...12L,liu17b,liu26ni}. Because the contaminating material has a close-to-solar isotopic composition, it drags the measured isotopic compositions toward solar values, so that the measured isotopic anomalies are lower limits to the intrinsic ones.

Three strategies have been adopted to minimize these effects before, during, and after the analysis. Before analysis, additional acid cleaning removes material from grain surfaces. This treatment reduced the fraction of MS grains with close-to-solar Ba isotopic compositions from $\sim$20--50\% to $\sim$3\%~\citep{Liu2014ApJ...786...66L} and that with close-to-solar Sr isotopic compositions from $\sim$30\% to $\sim$10\%~\citep{Liu2015ApJ...803...12L}. During analysis, NanoSIMS isotope imaging with a finely focused primary ion beam ($\sim$100--300~nm) records the spatial distribution of the signals within each grain. In all cases observed so far, Ni enrichments at grain surfaces are associated with closer-to-solar Ni isotopic compositions, pointing to surface contamination~\citep[][{their Supplementary Fig.~2}]{liu26ni}. Restricting the regions of interest to grain interiors during data reduction therefore suppresses this contribution. The new Ni data of~\citet{liu26ni} were obtained in this way and are systematically more anomalous than earlier RIMS data for bulk grains~\citep{Trappitsch2018GeCoA.221...87T}. After analysis, contaminated grains can be identified by comparing the isotopic compositions of two elements to AGB model predictions~\citep{barzyk07,liu17b}. In a four-isotope plot of ratios that are insensitive to AGB model parameters, intrinsic compositions should lie along the predicted AGB trajectories, so grains deviating from them beyond their uncertainties can be flagged as contaminated. The efficiency of this test, however, depends on measurement precision, because a contaminated grain with large errors can still agree with the model trajectories.

For the data considered in this work, the Si, Ti, and Ni isotopic compositions are therefore largely free of contamination. For Sr and Ba, MS grains with $\delta(^{84}{\rm Sr}/^{86}{\rm Sr}) < -500$\textperthousand\footnote{Isotopic compositions are expressed in $\delta$ notation, $\delta(^{i}{\rm X}/^{j}{\rm X}) = [(^{i}{\rm X}/^{j}{\rm X})_{\rm sample}/(^{i}{\rm X}/^{j}{\rm X})_{\odot} - 1] \times 1000$, i.e., as deviations in parts per thousand (\textperthousand) from the solar isotope ratio.}\ and $\delta(^{135}{\rm Ba}/^{136}{\rm Ba}) < -400$\textperthousand\ are most likely free of contamination~\citep{Liu2014ApJ...786...66L,Liu2015ApJ...803...12L}. In contrast, the Mo isotopic data are likely affected by contamination to varying degrees, especially for grains with close-to-solar Mo isotopic compositions. This explains why a number of grains overlap with model predictions for the O-rich phase, during which SiC is not expected to condense (Sect.~\ref{subsec:parent_stars}).

\subsection{Data selection}\label{subsec:data_selection}
Isotopic data for presolar SiC grains are compiled in the Presolar Grain Database~\citep[PGD;][]{stephan24}. The PGD, however, is a compilation of data obtained with different techniques, for different purposes, and of different quality, including data acquired without the contamination-mitigation strategies described above. Combining such data indiscriminately can blur or bias the intrinsic isotopic signatures, so datasets must be chosen according to the scientific question being addressed. For MS grains, large datasets exist for all the isotope systems considered here. For Y and Z grains, heavy-element isotopic data have become available only recently, for Mo~\citep{liu19}, Sr and Ba~\citep{Liu2022EPJA...58..216L}, and correlated Si, Ti, and Ni~\citep{liu26ni}.

Because Si and Ti are not affected by contamination (Sect.~\ref{subsec:contamination}), we use all Si and Ti isotopic data for MS, Y, and Z grains in the 2026-05-19 version of the PGD with 1$\sigma$ uncertainties smaller than 15\textperthousand\ in $\delta(^{29}{\rm Si}/^{28}{\rm Si})$ and $\delta(^{30}{\rm Si}/^{28}{\rm Si})$ and smaller than 50\textperthousand\ in $\delta(^{50}{\rm Ti}/^{48}{\rm Ti})$ (Figs.~\ref{fig:si_pgd} and \ref{fig:ti_pgd}). For Ni, we use the data of~\citet{liu26ni}, which were obtained with contamination suppressed by ion imaging. 
For Mo, Sr, and Ba, we adopt presolar grain data from PGD. Specifically, for MS grains, we restrict our comparison to measurements performed with the Chicago Instrument for Laser Ionization \citep[CHILI;][]{stephan16}. As demonstrated by \citet{stephan16}, CHILI provides substantially improved spatial resolution and sensitivity compared to earlier analytical techniques, effectively mitigating terrestrial and solar system surface contamination and eliminating critical isobaric interferences on trace elements. For the anomalous Y and Z grain populations, we adopt the Mo datasets from~\citet{liu19}, and the Sr and Ba datasets from~\citet{Liu2022EPJA...58..216L}.
The Y and Z grains analyzed for Mo, Sr, and Ba are generally smaller than the corresponding MS grains~\citep{liu19,Liu2022EPJA...58..216L} and are therefore more likely to have suffered from contamination. We do not apply any selection to these data; the criteria given in Sect.~\ref{subsec:contamination} allow the reader to judge which grains are most likely affected by contamination. As discussed in Sect.~\ref{subsec:contamination}, contamination drags the grain compositions toward the solar composition, so that contaminated grains can overlap with the model predictions for the O-rich phase, during which SiC is not expected to condense. Contamination, however, cannot explain offsets of the grain data from the model trajectories in directions other than toward the solar composition; such offsets must have another origin, for example, uncertainties in the stellar models and nuclear inputs.

We do not consider the C, N, and Al isotopic compositions of the grains, because interpreting them in the context of stellar nucleosynthesis is complex~\citep{liu21}. Standard FUNS models predict higher $^{12}$C/$^{13}$C and $^{26}$Al/$^{27}$Al ratios ($t_{1/2} = 0.72$~Myr for $^{26}$Al) and a narrower range of $^{14}$N/$^{15}$N ratios than are present in MS grain data. The inconsistent C and N isotope ratios are probably the result of cool bottom processing (CBP) in the parent stars: envelope material is circulated to deep regions where H-burning reactions can take place at enhanced temperatures, increasing the production of $^{13}$C, $^{14}$N, and $^{26}$Al~\citep{wasserburg95}. Even when CBP is taken into account, none of the models reach the lowest $^{14}$N/$^{15}$N ratios of the grains, and the predicted $^{26}$Al/$^{27}$Al ratios remain higher than observed~\citep{liu21}. CBP is not included in our models. Its mechanism is uncertain, and its implementation requires additional free parameters, such as the maximum temperature reached by the circulating material and the rate of mass transport~\citep{palmerini11}. Moreover, a self-consistent treatment of such mixing requires the equations for mixing and nuclear burning to be solved simultaneously, while we adopted the operator split method. 
We defer the analysis of the C, N, and Al isotopes to future work.

\section{Comparison with grain data}\label{sec:discussion}
In this section, we compare the predictions of the new magnetic FUNS models with the isotopic compositions of MS, Y, and Z grains. We first discuss the Si and Ti isotopic compositions, which are affected by both Galactic chemical evolution (GCE) and the $s$-process (Sect.~\ref{subsec:siti}). Then, based on the new magnetic FUNS AGB model calculations, we describe the $s$-process behavior, especially the role of the relevant branching points, for the Mo (Sect.~\ref{subsec:mo_data}), Ni (Sect.~\ref{subsec:ni_data}), and Sr and Ba (Sect.~\ref{subsec:srba_data}) isotopes. Finally, we combine all isotopic constraints to infer the ranges of masses and metallicities of the parent stars of the three grain types (Sect.~\ref{subsec:parent_stars}). All nucleosynthesis results are reported on our online MARTINI Platform~\footnote{\url{https://martini.oa-abruzzo.inaf.it}}, dedicated to stellar nucleosynthesis and the study of kilonovae~\citep{Bezmalinovich2026A&A}. The platform already hosts nucleosynthesis yields from the slow neutron capture process ($s$-process), transferred from the discontinued FRUITY database web pages~\citep{cristallo11,cristallo15}, as well as neutron star merger yields~\citep{Loffredo2026}.
\subsection{Si and Ti isotopic data}\label{subsec:siti}
\begin{figure*}[!t]
  \centering
  \IfFileExists{grains_si_pgd.pdf}{\includegraphics[width=17cm]{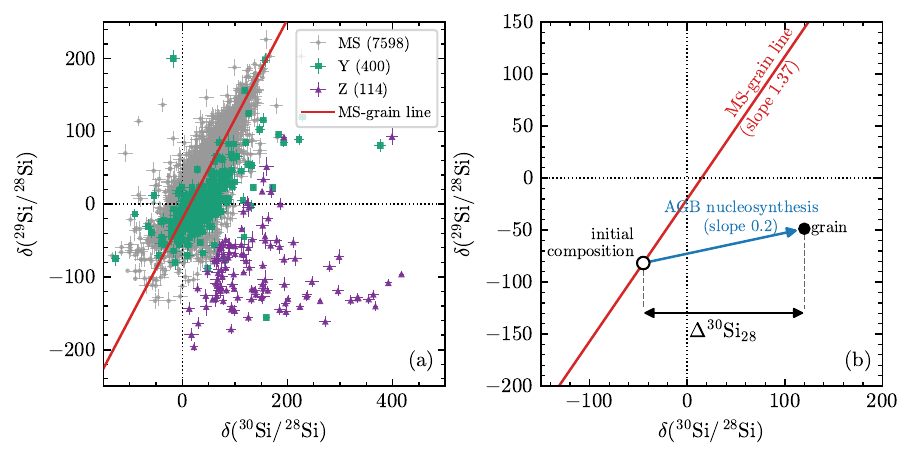}}{\fbox{\parbox{16cm}{\centering Figure file grains\_si\_pgd.pdf to be uploaded}}}
  \caption{Si isotopic compositions of MS, Y, and Z grains from the Presolar Grain Database~\citep[{version 2026-05-19};][]{stephan24}; only grains with 1$\sigma$ errors smaller than 15\textperthousand\ in both Si isotope ratios are shown. (a) $\delta(^{29}{\rm Si}/^{28}{\rm Si})$ versus $\delta(^{30}{\rm Si}/^{28}{\rm Si})$. Error bars are 1$\sigma$. The red line represents the line defined by the MS grains, $\delta(^{29}{\rm Si}/^{28}{\rm Si}) = 1.37\,\delta(^{30}{\rm Si}/^{28}{\rm Si}) - 20$\textperthousand. (b) Schematic illustration of the definition of $\Delta^{30}{\rm Si}_{28}$~\citep{Liu2022EPJA...58..216L}: AGB nucleosynthesis shifts the envelope composition from its initial value on the MS-grain line (red line) along a line with a slope of 0.2, and $\Delta^{30}{\rm Si}_{28}$ is the horizontal distance between the initial and final compositions.%
  }
  \label{fig:si_pgd}
\end{figure*}
\begin{figure*}[!t]
  \centering
  \IfFileExists{grains_ti_pgd.pdf}{\includegraphics[width=17cm]{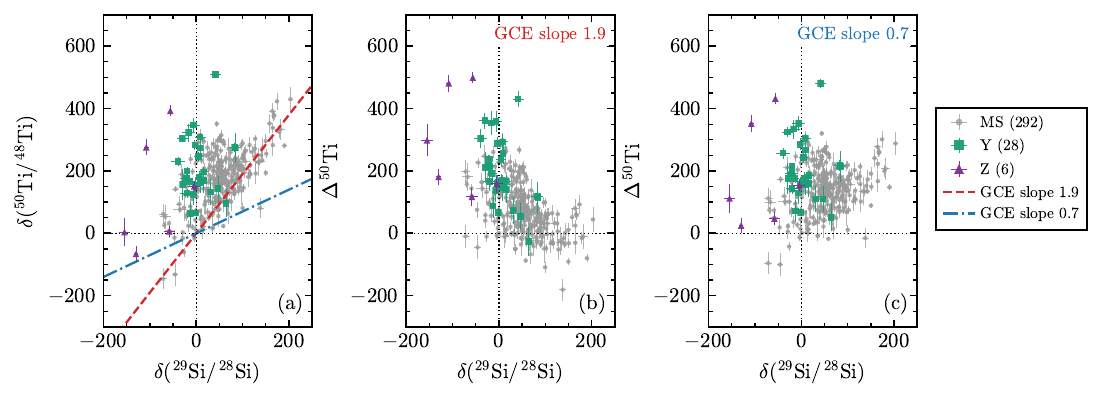}}{\fbox{\parbox{16cm}{\centering Figure file grains\_ti\_pgd.pdf to be uploaded}}}
  \caption{(a) $\delta(^{50}{\rm Ti}/^{48}{\rm Ti})$ versus $\delta(^{29}{\rm Si}/^{28}{\rm Si})$ for MS, Y, and Z grains from the Presolar Grain Database~\citep[{version 2026-05-19};][]{stephan24}, with two assumed GCE trends through the solar composition with slopes of 1.9 (dashed line) and 0.7 (dash-dotted line). (b, c) $\Delta^{50}{\rm Ti}$, the deviation of $\delta(^{50}{\rm Ti}/^{48}{\rm Ti})$ from the assumed GCE trend, for slopes of 1.9 and 0.7, respectively. Only grains with 1$\sigma$ errors smaller than 15\textperthousand\ in $\delta(^{29}{\rm Si}/^{28}{\rm Si})$ and 50\textperthousand\ in $\delta(^{50}{\rm Ti}/^{48}{\rm Ti})$ are shown. Error bars are 1$\sigma$; in panels (b) and (c), the $\delta(^{29}{\rm Si}/^{28}{\rm Si})$ errors are propagated into $\Delta^{50}{\rm Ti}$.}
  \label{fig:ti_pgd}
\end{figure*}
Silicon and Ti differ from the heavier elements discussed in Sects.~\ref{subsec:mo_data}--\ref{subsec:srba_data} in that the amounts of their isotopes produced in AGB stars are small compared with those inherited from the interstellar gas from which the parent stars formed. The Si and Ti isotopic compositions of SiC grains are therefore significantly affected by the initial compositions of their parent stars, which were set by GCE, that is, the progressive enrichment of the interstellar medium by the ejecta of earlier stellar generations~\citep{ZINNER2014181,Liu2022EPJA...58..216L}. The situation is different for Mo, whose isotopes are significantly produced by the $s$-process (Sect.~\ref{subsec:mo_data}): in the $2\,M_\odot$, $Z = 0.02$ model with the smallest $s$-process enrichments at the surface, for example, the envelope abundances of $^{95}$Mo, $^{96}$Mo, and $^{98}$Mo increase by factors of about 2--3.5 by the last TDU. In contrast, Si and Ti are only weakly produced: in the same model, the envelope abundances of $^{29}$Si and $^{30}$Si increase by only 0.1\% and 1.2\%, respectively, whereas that of $^{28}$Si remains unchanged. The envelope Si isotopic composition, especially $\delta(^{29}{\rm Si}/^{28}{\rm Si})$, therefore primarily reflects the initial stellar composition. The effect of GCE is not considered in the models, as they all adopt the solar-scaled isotopic composition (Sect.~\ref{subsec:mixture}; \citealt{lodders21}).

In a plot of $\delta(^{29}{\rm Si}/^{28}{\rm Si})$ versus $\delta(^{30}{\rm Si}/^{28}{\rm Si})$ (Fig.~\ref{fig:si_pgd}a), the MS grains define a line with a slope of about 1.37~\citep{stephan24}, which reflects the GCE of the initial Si isotopic compositions of their parent stars~\citep{Hoppe2021ApJ...913...10H,Liu2022EPJA...58..216L}. AGB nucleosynthesis mainly increases the abundance of $^{30}$Si through neutron captures in the He intershell, particularly when the \nean~source is activated during TPs, and shifts the envelope composition away from the GCE line along a line with a slope of about 0.2 in the magnetic FUNS models~\citep{Liu2022EPJA...58..216L}. Following \citet{Liu2022EPJA...58..216L}, we therefore quantify the AGB contribution to $^{30}$Si as $\Delta^{30}{\rm Si}_{28} = [1.37\,\delta(^{30}{\rm Si}/^{28}{\rm Si}) - \delta(^{29}{\rm Si}/^{28}{\rm Si})]/1.17$, that is, the horizontal distance between the grain composition and the initial composition of its parent star on the GCE line (i.e., the MS-grain line in~Fig.~\ref{fig:si_pgd}b; see also \citealt{Hoppe1997ApJ...487L.101H}). As the GCE trend is well defined by the large number of MS grains, $\Delta^{30}{\rm Si}_{28}$ was proposed to reflect varying $^{30}$Si production in AGB stars~\citep{Hoppe1997ApJ...487L.101H}. In the models, the production of $^{30}$Si depends on how strongly the \nean~source is activated: it is at most about $+60$\textperthousand\ in the $2\,M_\odot$ models and reaches about $+200$\textperthousand\ and $+400$\textperthousand\ in the $2.5\,M_\odot$ and $3\,M_\odot$ models with $Z=0.003$, respectively. As shown in Sect.~\ref{subsec:parent_stars}, however, the hottest models are excluded by the other neutron-capture isotopic signatures of the grains, so that the large $^{30}$Si excesses of Y and Z grains cannot be attributed to AGB nucleosynthesis.

The Ti isotopes are less straightforward. The neutron-magic $^{50}$Ti ($N=28$) is the Ti isotope most affected by the $s$-process, but its GCE trend cannot be defined independently of AGB nucleosynthesis, because all MS grains carry $s$-process $^{50}$Ti excesses. \citet{Zinner2007GeCoA..71.4786Z} corrected $\delta(^{50}{\rm Ti}/^{48}{\rm Ti})$ for GCE by assuming a steep GCE trend with $\delta(^{29}{\rm Si}/^{28}{\rm Si})$ and found larger $^{50}$Ti excesses, $\Delta^{50}{\rm Ti}$, in Y and Z grains than in MS grains, which they attributed to higher neutron-to-seed ratios in the lower-metallicity parent stars of Y and Z grains. Figure~\ref{fig:ti_pgd} shows, however, that this trend depends entirely on the assumed GCE slope. For a slope of 1.9, the median $\Delta^{50}{\rm Ti}$ of the grains with small errors (Fig.~\ref{fig:ti_pgd}) increases from 65\textperthousand\ (MS) to 180\textperthousand\ (Y) and 240\textperthousand\ (Z), whereas for a slope of 0.7 the Z grains (133\textperthousand) are indistinguishable from the MS grains (136\textperthousand). Before any correction, the median $\delta(^{50}{\rm Ti}/^{48}{\rm Ti})$ values of MS and Y grains are similar (175\textperthousand\ and 179\textperthousand), whereas that of Z grains is lower (79\textperthousand), although only six Z grains meet the error criterion. The same limitation applies to $\Delta^{50}{\rm Ti}_{48}$ defined in the $\delta(^{46}{\rm Ti}/^{48}{\rm Ti})$--$\delta(^{50}{\rm Ti}/^{48}{\rm Ti})$ plane~\citep{Liu2022EPJA...58..216L}. We therefore do not use $\Delta^{50}{\rm Ti}$ as a probe of the neutron exposure in the parent stars.

\subsection{Mo isotopic data}\label{subsec:mo_data}
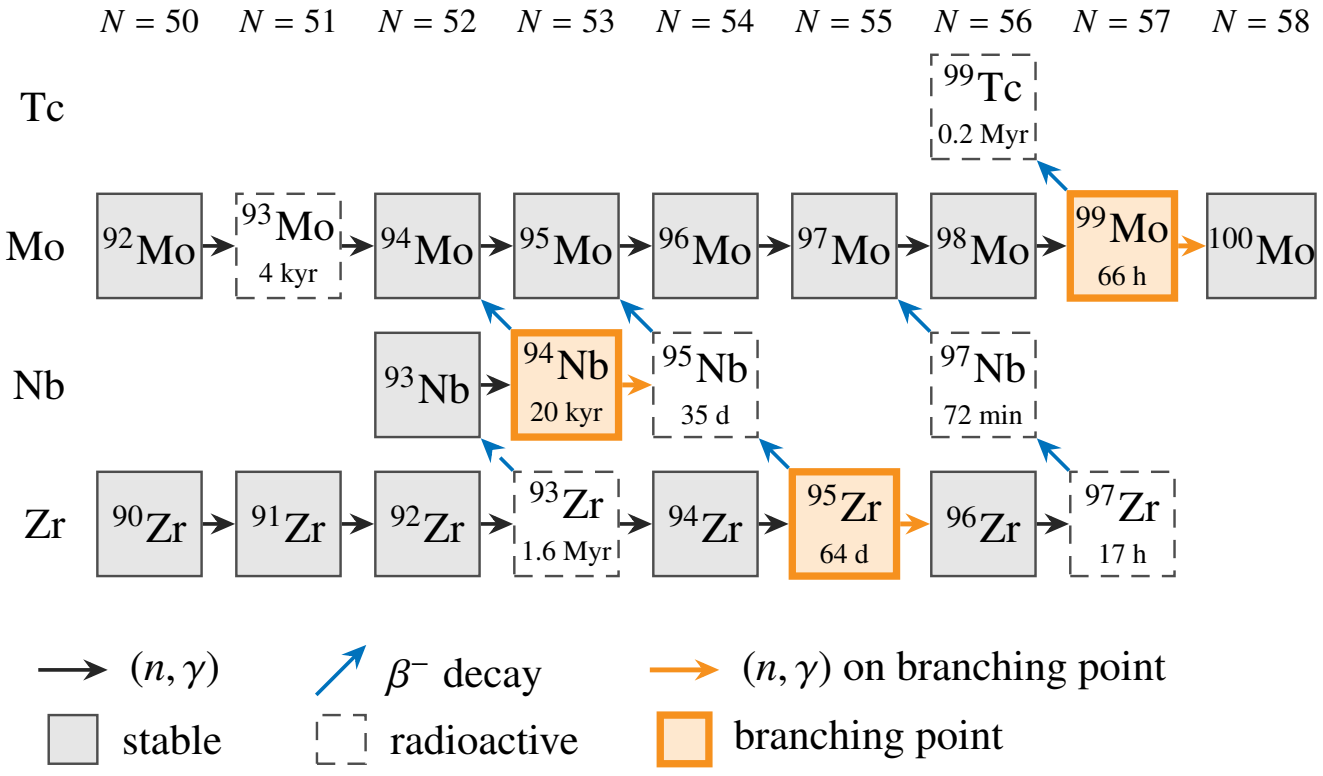
\begin{figure}[!t]
  \resizebox{\hsize}{!}{\input{grains_mo_flow}}  
  \caption{Schematic $s$-process flow in the Zr--Nb--Mo region. Stable isotopes are shown as grey boxes, and radioactive isotopes as dashed boxes with their terrestrial half-lives. Black arrows indicate neutron captures, blue arrows $\beta^-$ decays (dashed for the slow decay of $^{93}$Zr), and orange arrows neutron captures on the branching points $^{94}$Nb, $^{95}$Zr, and $^{99}$Mo (orange boxes), which compete with their $\beta^-$ decays depending on the neutron density and temperature.}
  \label{fig:mo_flow}
\end{figure}
\begin{figure*}[!t]
  \centering
  \includegraphics[width=17cm]{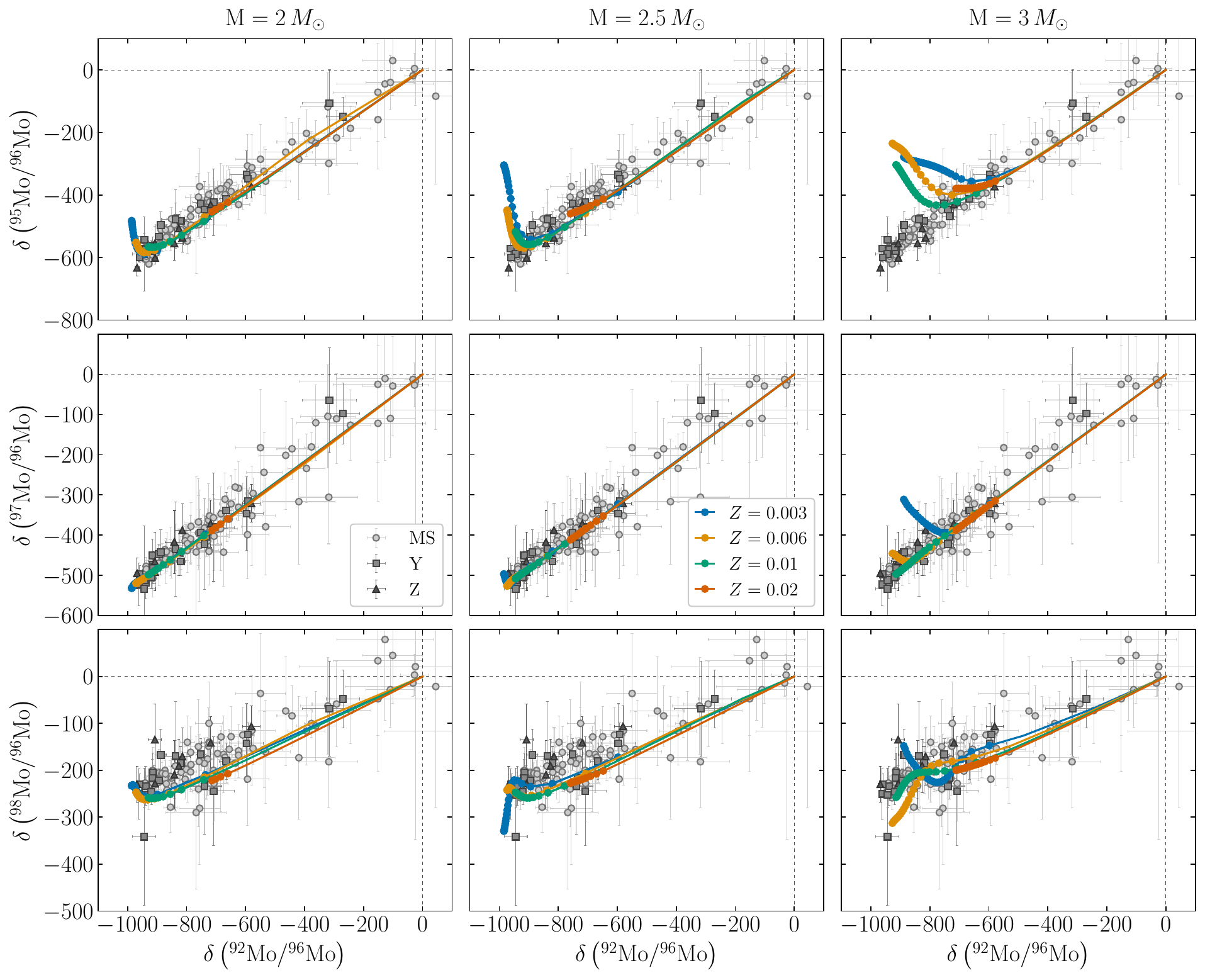}
  \caption{$^{95}$Mo, $^{97}$Mo, and $^{98}$Mo isotopic compositions of presolar SiC grains compared with surface envelope abundance predictions from our magnetic FUNS AGB models. Isotopic compositions are expressed in conventional $\delta$-notation relative to $^{96}$Mo. Symbols denote MS, Y, and Z grains; lines correspond to O-rich phases (${\rm C/O<1}$), while lines with filled symbols correspond to C-rich phases (${\rm C/O>1}$). Error bars are 2$\sigma$.}  
  \label{fig:grains_mo1}
\end{figure*}
\begin{figure*}[!t]
  \centering
  \includegraphics[width=17cm]{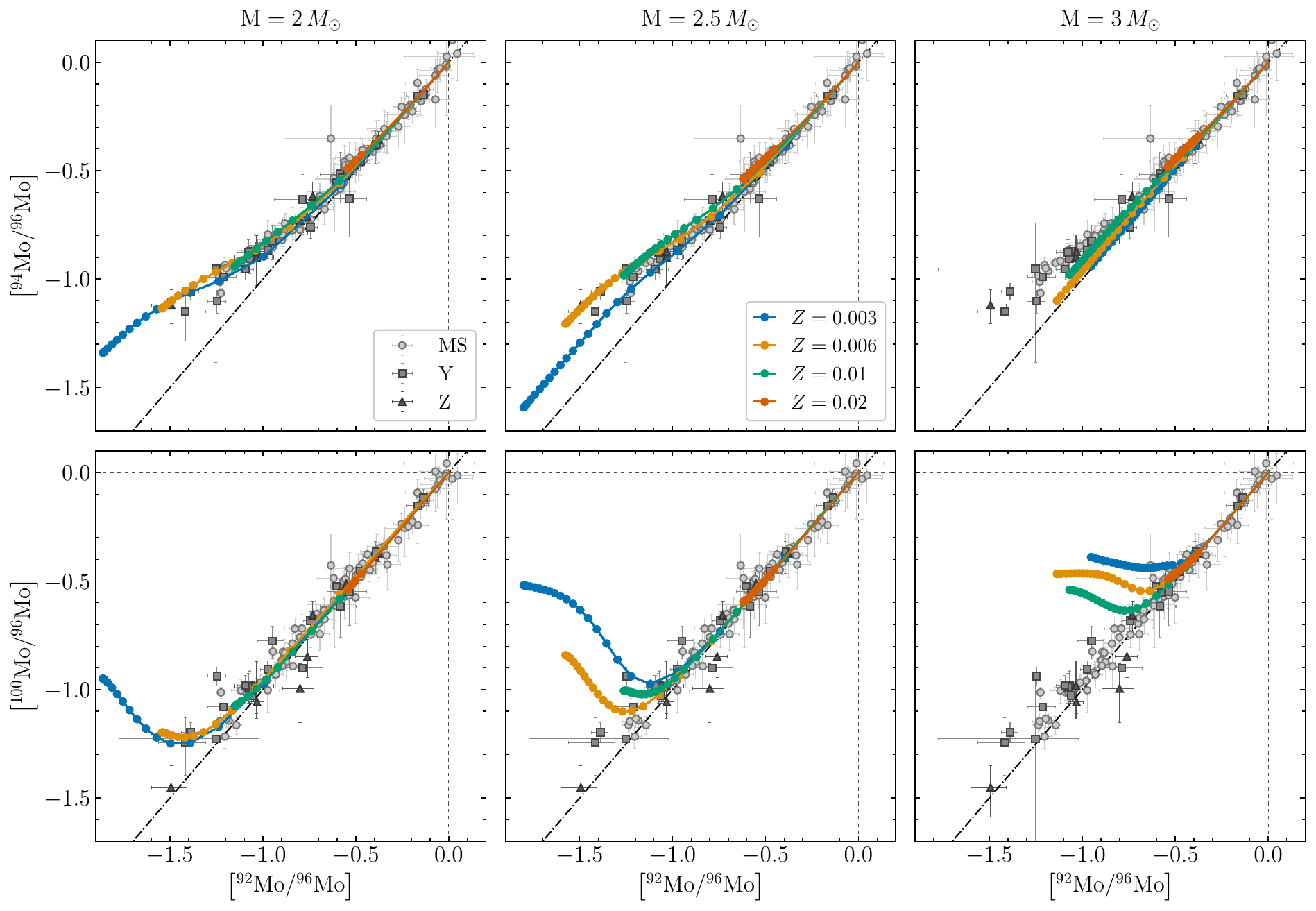}
  \caption{Same as Fig.~\ref{fig:grains_mo1}, but showing the $^{94}$Mo and $^{100}$Mo isotopic ratios on a logarithmic scale, $[^{i}{\rm Mo}/^{96}{\rm Mo}] = \log_{10}[(^{i}{\rm Mo}/^{96}{\rm Mo})/(^{i}{\rm Mo}/^{96}{\rm Mo})_\odot]$. The logarithmic representation highlights model differences in the regime where ratios approach $\delta \simeq -1000$\textperthousand\ \citep[e.g.,][]{liu19}.}
  \label{fig:grains_mo2}
\end{figure*}

Figure~\ref{fig:mo_flow} illustrates the $s$-process flow in the Zr--Nb--Mo region. The $s$-process flow in this region is complex, because the production of Mo isotopes is controlled by several branching points that lie along the Zr and Nb isotopic chains. The main $s$-process path proceeds along the Zr isotopes to the branching point at $^{95}$Zr ($t_{1/2} = 64$~d), whose $\beta^-$ decay feeds $^{95}$Mo through $^{95}$Nb ($t_{1/2} = 35$~d), and then along the Mo isotopes to the branching point at $^{99}$Mo ($t_{1/2} = 66$~h), which decays to $^{99}$Tc ($t_{1/2} = 0.21$~Myr). Off this path, $^{92}$Mo and $^{94}$Mo are traditionally attributed to the $p$-process, $^{96}$Mo is an $s$-only isotope shielded from the $r$-process by $^{96}$Zr, and $^{100}$Mo is mainly produced by the $r$-process~\citep{Prantzos2020MNRAS}. At high neutron densities, neutron captures on $^{95}$Zr feed $^{96}$Zr, which in turn captures a neutron and produces $^{97}$Mo through the $\beta^-$ decays of $^{97}$Zr ($t_{1/2} = 17$~h) and $^{97}$Nb ($t_{1/2} = 72$~min), so that part of the flow bypasses $^{95}$Mo and $^{96}$Mo, whereas neutron captures on $^{99}$Mo produce $^{100}$Mo. The third branching point, at $^{94}$Nb ($t_{1/2} = 20$~kyr), controls the $s$-process contribution to $^{94}$Mo: $^{94}$Nb, produced by neutron captures on $^{93}$Nb, either $\beta^-$-decays to $^{94}$Mo or captures a neutron to feed $^{95}$Nb and hence $^{95}$Mo. Its $\beta^-$-decay rate increases strongly with temperature~\citep{Takahashi1987ADNDT..36..375T}, which makes $^{94}$Mo particularly sensitive to the TP temperature. The neutron-capture cross sections of $^{94}$Nb and $^{94}$Mo have recently been measured~\citep{Balibrea2026PhRvL.137h2701B,Mucciola26}. In the following, we first discuss the effects of the $^{95}$Zr and $^{99}$Mo branching points and then that of the $^{94}$Nb branching point.

Figures~\ref{fig:grains_mo1} and \ref{fig:grains_mo2} show the full suite of magnetic FUNS AGB model predictions for the Mo isotopes, compared with the MS, Y, and Z grain data. Because the Mo isotopes are significantly produced in AGB stars (Sect.~\ref{subsec:siti}), the envelope Mo isotopic composition is dominated by newly produced material and is largely insensitive to the initial stellar composition. Consequently, the data--model discrepancies in these figures most likely reflect uncertainties in the stellar models and nuclear inputs rather than in the initial composition. In the $2\, M_\odot$ models, the $Z = 0.003$ case reaches temperatures high enough to partially activate the branching points at $^{95}$Zr and $^{99}$Mo toward the end of the C-rich phase, resulting in an up-bend in both the $^{95}{\rm Mo}/^{96}{\rm Mo}$ and $^{100}{\rm Mo}/^{96}{\rm Mo}$ ratios, whereas the $Z = 0.006$ case shows only a slight up-bend in $^{100}{\rm Mo}/^{96}{\rm Mo}$. The $2.5\,M_\odot$ models follow similar trends, but with more pronounced effects owing to their higher TP temperatures: for $Z \leq 0.006$, the more efficient activation of the $^{95}$Zr and $^{99}$Mo branching points enhances the production of $^{95}$Mo and $^{100}$Mo, resulting in a more pronounced up-bend in the $\delta(^{95}{\rm Mo}/^{96}{\rm Mo})$ and $\delta(^{100}{\rm Mo}/^{96}{\rm Mo})$ ratios relative to the $2\,M_\odot$ cases. These effects are strongest in the $3\,M_\odot$ models with $Z \le 0.01$, in which the enhanced flow through $^{96}$Zr also increases the production of $^{97}$Mo, resulting in an up-bend in $\delta(^{97}{\rm Mo}/^{96}{\rm Mo})$, while $\delta(^{98}{\rm Mo}/^{96}{\rm Mo})$ shows a down-bend in the hottest models, due to the substantial production of $^{96}{\rm Mo}$ fed by the $\beta$-decay of accumulated $^{96}{\rm Zr}$ once the neutron flux quenches. In the $3\,M_\odot$ model with $Z \le 0.003$ the flux is high enough to bypass also $^{96}$Zr, preventing the replenishment of $^{96}$Mo at the end of the TP as the neutron density drops.

Turning to the $^{94}$Nb branching point, the mechanism governing $^{94}$Mo synthesis involves a delicate interplay between interpulse radiative burning and convective TPs. In the $^{13}$C pocket, $^{94}$Mo is first produced by the $\beta^-$ decay of $^{94}$Nb, but it is then largely destroyed by neutron captures before the end of the interpulse phase. Its production resumes during the TPs, when peak convective temperatures reach $T^{\rm TP}_{\rm max} \sim 300$~MK and neutron densities $N_n \sim 10^{11}\ {\rm cm}^{-3}$. Under these conditions, the $\beta^-$ decay of $^{94}$Nb is accelerated by the high temperature, so that the production of $^{94}$Mo exceeds its destruction. Subsequent recurrent TDU episodes mix this $^{94}$Mo-enriched intershell material into the convective envelope.

Our models therefore predict a net production of $^{94}$Mo, in contrast to earlier post-processing calculations~\citep[e.g.,][]{liu19,palmerini21}, in which $^{94}$Mo was systematically underproduced. More recent post-processing models that include an improved treatment of $\beta$-decay rates as a function of temperature and density are also able to recover a net production of $^{94}$Mo~\citep{szanyi25}. In our models, this issue does not arise because the nucleosynthesis is computed with a fully coupled, extended nuclear network throughout the stellar evolution.

In the $2\,M_\odot$ models, decreasing metallicity is accompanied by progressively higher $T^{\rm TP}_{\rm max}$, bringing the TPs closer to the conditions that favor net $^{94}$Mo production. As a result, the cumulative surface enrichment increases from $\sim +10\%$ at solar metallicity to more than $+200\%$ at $Z = 0.003$. The behavior of $^{94}$Mo undergoes a transition across the temperature range $T^{\rm TP}_{\rm max} \approx 300\text{--}320$~MK. In this window, the progressive activation of the \nean~reaction increases peak neutron densities toward $10^{12}\ {\rm cm}^{-3}$, enhancing neutron captures on $^{94}$Mo during the pulses. Above $T^{\rm TP}_{\rm max} \approx 320$~MK, destruction completely overwhelms production, causing the intershell material to become $^{94}$Mo-depleted. This transition explains the behavior of $^{94}$Mo in the hotter models. The $2.5\,M_\odot$, $Z = 0.003$ model reaches $T^{\rm TP}_{\rm max} = 321$~MK, at which point the high neutron densities during pulses severely destroy $^{94}$Mo. Similarly, all $3\,M_\odot$ models with $Z \le 0.01$ exceed $320$~MK. Under these extreme conditions, $^{94}$Mo is efficiently destroyed by neutron captures during TPs, with the $Z = 0.003$ model showing even a net surface depletion ($\sim -3\%$).

\subsection{Ni isotopic data}\label{subsec:ni_data}

\begin{figure*}[!t]
  \centering
  \includegraphics[width=17cm]{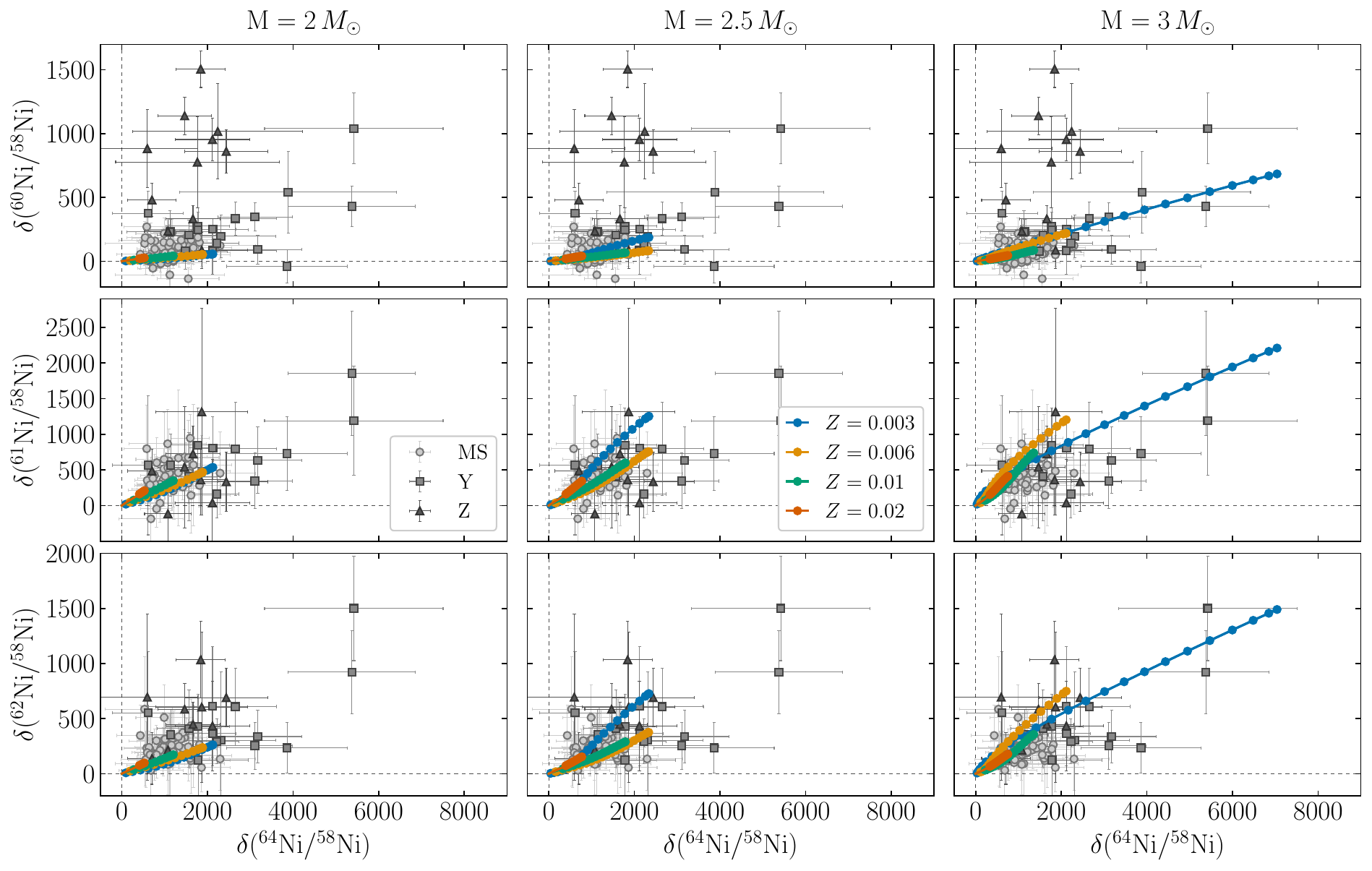}
  \caption{Same as Fig.~\ref{fig:grains_mo1}, but showing the Ni isotopic compositions of presolar SiC grains compared with model predictions. Isotopic values are expressed in $\delta$-notation relative to $^{58}$Ni.} 
  \label{fig:grains_ni}
\end{figure*}

Figure~\ref{fig:grains_ni} shows the magnetic FUNS AGB model predictions for the Ni isotopes, compared with the MS, Y, and Z grain data. Like Si and Ti (Sect.~\ref{subsec:siti}), most Ni isotopes are only modestly produced in AGB stars: in the $2\,M_\odot$, $Z = 0.02$ model, the envelope abundances of $^{61}$Ni, $^{62}$Ni, and $^{64}$Ni increase by factors of 1.2, 1.1, and 1.5, respectively, by the last TDU, whereas those of $^{58}$Ni and $^{60}$Ni remain within a few percent of their initial values. The envelope Ni isotopic composition, especially $\delta(^{60}{\rm Ni}/^{58}{\rm Ni})$, therefore retains a strong memory of the initial stellar composition. Because the $s$-process produces only small $^{60}$Ni excesses except in the hottest models (Fig.~\ref{fig:grains_ni}; \citealt{Trappitsch2018GeCoA.221...87T,Liu2018ApJ...865..112L}), the $\delta(^{60}{\rm Ni}/^{58}{\rm Ni})$ values of the grains are dominated by the initial compositions of their parent stars, inherited from GCE.

Two branching points, at $^{59}$Ni ($t_{1/2} = 76$~kyr) and $^{63}$Ni ($t_{1/2} = 101$~yr), can affect the $s$-process flow in the Ni region, but their effects are weak. The half-life of $^{63}$Ni decreases to a few years at stellar temperatures~\citep{Takahashi1987ADNDT..36..375T}. At the low neutron densities of the radiative $^{13}$C-pocket burning ($N_n \approx 10^{6}$--$10^{7}\ {\rm cm}^{-3}$), its $\beta^-$ decay competes efficiently with neutron capture and diverts part of the flow to $^{63}$Cu. Neutron capture on $^{63}$Ni dominates only at the higher neutron densities reached during TPs when the \nean~source becomes activated~\citep{Lederer2013PhRvL.110b2501L}. Neutron captures on $^{63}$Cu also produce $^{64}$Cu ($t_{1/2} = 12.7$~h), which decays to $^{64}$Ni in about 60\% of cases. Because both paths converge on $^{64}$Ni and its MACS is small, $^{64}$Ni accumulates and is the most enhanced Ni isotope in the envelope.

In the $2\,M_\odot$ models and in the $2.5\,M_\odot$ models with $Z \ge 0.01$, the predictions for different metallicities lie closely along the same lines in the respective panels of Fig.~\ref{fig:grains_ni}, which point to a common $s$-process end-member. The convergence of these models toward a single $s$-process end-member indicates that local equilibrium, $\sigma N \approx$ constant, is established in the Ni region, so that the end-member composition is set by the ratios of the $(\mathrm{n},\mathrm{\gamma})$ cross sections of the respective Ni isotopes~\citep{burbidge57,kappeler11}. Consequently, the two branching points remain closed in these cooler models. Lower metallicity increases the neutron-to-seed ratio and thus the amount of $s$-process material mixed into the envelope, extending the predictions toward more extreme compositions.

Both branching points are activated in the $2.5\,M_\odot$ models with $Z = 0.006$ and $0.003$ and in the $3\,M_\odot$ models, in which the \nean~source raises the neutron density during TPs. More $^{59}$Ni then captures neutrons to produce $^{60}$Ni and, subsequently, $^{61}$Ni and $^{62}$Ni, so that these isotopes are enhanced relative to $^{64}$Ni, and the predictions move above the lines defined by the cooler models. The effect is strongest in the $3\,M_\odot$, $Z=0.003$ model, which reaches the highest temperature in our grid ($T^{\rm TP}_{\rm max} = 351$~MK): $\delta(^{60}{\rm Ni}/^{58}{\rm Ni})$ exceeds $500$\textperthousand, and $\delta(^{61}{\rm Ni}/^{58}{\rm Ni})$ and $\delta(^{62}{\rm Ni}/^{58}{\rm Ni})$ exceed $2000$\textperthousand. 
The high neutron flux together with the higher neutron-to-seed ratio at low metallicity also produces a strong increase in $\delta(^{64}{\rm Ni}/^{58}{\rm Ni})$, to about $7000$\textperthousand, due to the activation of the $^{63}$Ni branching point. 

%

\subsection{Sr and Ba isotopic data}\label{subsec:srba_data}
The available Sr and Ba isotopic data for presolar SiC grains, especially for Y and Z grains, are limited and have large uncertainties~\citep{Liu2022EPJA...58..216L}. We therefore use them mainly to test whether the conclusions drawn from the other isotope systems are consistent with the Sr and Ba isotopic compositions, rather than as independent probes of the parent stars. The full comparison of the model predictions with the Sr and Ba isotopic data is shown in Figs.~\ref{fig:grains_sr} and \ref{fig:grains_ba} (Appendix~\ref{app:srba}). Detailed descriptions of the $s$-process nucleosynthesis in the Sr and Ba regions can be found in \citet{Liu2015ApJ...803...12L} and \citet{Liu2022EPJA...58..216L}. Here we provide a brief overview of the important branching points and their effects on the Sr and Ba isotope ratios.

In the Sr region, $^{84}$Sr is a $p$-only isotope, $^{86}$Sr and $^{87}$Sr are $s$-only isotopes~\citep{Prantzos2020MNRAS}, and $^{88}$Sr has a magic number of neutrons ($N=50$) and thus a small neutron-capture cross section, which makes it a bottleneck along the $s$-process path. The $s$-process flow is affected by the branching points at $^{85}$Kr and $^{86}$Rb. At high neutron densities, neutron captures on these isotopes feed $^{88}$Sr through $^{87}$Rb, bypassing $^{86}$Sr and $^{87}$Sr and thus increasing the $^{88}$Sr/$^{87}$Sr ratio. In the Ba region, $^{134}$Ba and $^{136}$Ba are $s$-only isotopes~\citep{Prantzos2020MNRAS}, and $^{138}$Ba is a bottleneck isotope with a magic number of neutrons ($N=82$). The $^{134}$Ba/$^{136}$Ba ratio is affected by the branching point at $^{134}$Cs, and the $^{137}$Ba/$^{136}$Ba ratio by that at $^{136}$Cs ($t_{1/2} = 13$~d): at high neutron densities, $^{136}$Cs captures a neutron to form $^{137}$Cs ($t_{1/2} = 30$~yr), which decays to $^{137}$Ba, instead of decaying to $^{136}$Ba. In addition, the abundances of the bottleneck isotopes $^{88}$Sr and $^{138}$Ba depend on the distribution of $^{13}$C in the $^{13}$C pocket~\citep{Liu2014ApJ...786...66L,Liu2015ApJ...803...12L}. As for Mo (Sect.~\ref{subsec:mo_data}), the $s$-process isotopes of Sr and Ba are significantly produced in AGB stars, so that their envelope isotopic compositions are largely insensitive to the initial stellar composition.

Figures~\ref{fig:grains_sr} and \ref{fig:grains_ba} show the model predictions for $\delta(^{88}{\rm Sr}/^{87}{\rm Sr})$ and $\delta(^{137}{\rm Ba}/^{136}{\rm Ba})$. For each mass, $\delta(^{88}{\rm Sr}/^{87}{\rm Sr})$ increases with decreasing metallicity, from about $-100$\textperthousand\ at $Z=0.02$ to about $+400$\textperthousand\ in the $2\,M_\odot$, $Z=0.003$ model, reflecting the increasing neutron-to-seed ratio. In the hotter models, the activation of the $^{85}$Kr and $^{86}$Rb branching points drives $\delta(^{88}{\rm Sr}/^{87}{\rm Sr})$ to much higher values, above $+1200$\textperthousand\ in the $2.5\,M_\odot$, $Z=0.003$ model. In contrast, $\delta(^{137}{\rm Ba}/^{136}{\rm Ba})$ stays close to $-400$\textperthousand\ in the cooler models and increases substantially only when the $^{136}$Cs branching point is activated, that is, in the $2.5\,M_\odot$, $Z=0.003$ model and in the $3\,M_\odot$ models with $Z \le 0.006$, reaching positive values in the $3\,M_\odot$, $Z=0.003$ model.

\subsection{Parent stars of MS, Y, and Z grains}\label{subsec:parent_stars}
%
\begin{figure*}[!t]
  \centering
   \includegraphics[width=17cm]{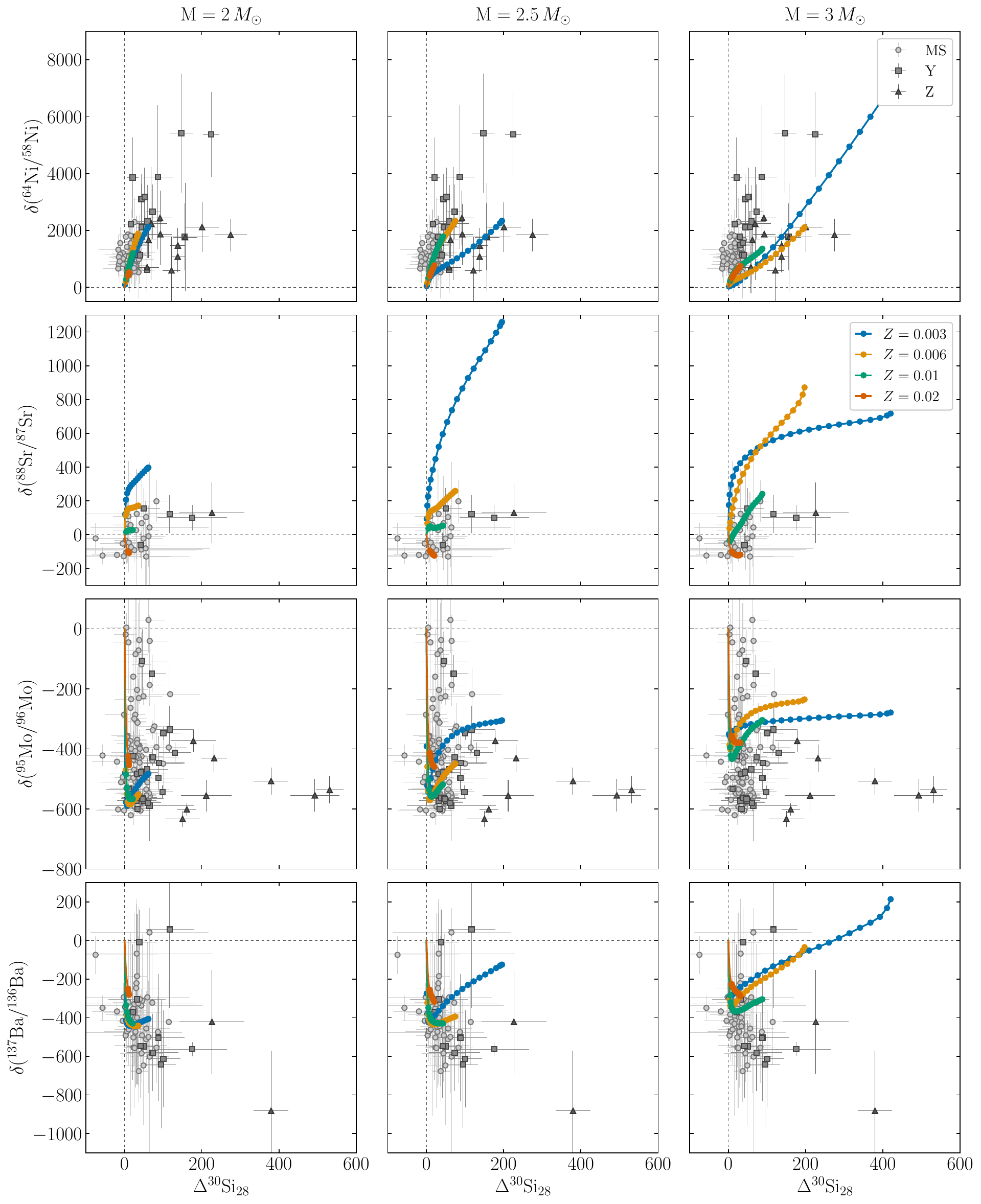}
  \caption{Same as Fig.~\ref{fig:grains_mo1}, but showing ${\rm \delta(^{64}Ni/^{58}Ni)}$, ${\rm \delta(^{88}Sr/^{87}Sr)}$, ${\rm \delta(^{95}Mo/^{96}Mo)}$, and ${\rm \delta(^{137}Ba/^{136}Ba)}$ vs. $\Delta ^{30}$Si values of presolar SiC grains compared with model predictions.} 
  \label{fig:grains_ni_sr_mo_ba_si}
\end{figure*}
Overall, MS, Y, and Z grains have similar Ti (Fig.~\ref{fig:ti_pgd}), Sr (Fig.~\ref{fig:grains_sr}), Mo (Figs.~\ref{fig:grains_mo1} and \ref{fig:grains_mo2}), and Ba (Fig.~\ref{fig:grains_ba}) isotopic ratios within uncertainties, except for $\delta(^{29}{\rm Si}/^{28}{\rm Si})$ (Fig.~\ref{fig:si_pgd}), $\Delta^{30}{\rm Si}_{28}$ (Fig.~\ref{fig:grains_ni_sr_mo_ba_si}), $\delta(^{46,47}{\rm Ti}/^{48}{\rm Ti})$~\citep{Zinner2007GeCoA..71.4786Z,liu26ni}, and $\delta(^{60}{\rm Ni}/^{58}{\rm Ni})$ (Fig.~\ref{fig:grains_ni}; \citealt{liu26ni}). The Y grains, however, generally show more anomalous isotopic compositions than MS and Z grains. This is implied by Fig.~\ref{fig:grains_mo2}, in which many Y grains show more extreme $^{96}$Mo enrichments than MS and Z grains, although the degree of Mo contamination varies among the grains. It is more obvious in Fig.~\ref{fig:grains_ni}, in which many Y grains exhibit the largest $^{64}$Ni excesses. 
Because of these extreme signatures, the origin of Y grains requires distinct nucleosynthetic explanations. To provide a clear context, we first discuss the origins of the MS and Z populations before evaluating the Y grains in detail.

For the MS and Z grains, \citet{liu26ni} found that those with $\delta(^{29}{\rm Si}/^{28}{\rm Si}) < -50$\textperthousand\ are characterized by large $^{60}$Ni excesses of up to about 1500\textperthousand, which are accompanied by only smaller $^{62}$Ni excesses and no resolvable $^{61}$Ni excesses. This Ni isotopic pattern points to localized pollution by sub-Chandrasekhar-mass Type Ia supernovae (SNe Ia) of the interstellar gas from which the parent stars of these grains formed. Based on this observation, \citet{liu26ni} classified the grains with $\delta(^{29}{\rm Si}/^{28}{\rm Si}) \geq -50$\textperthousand\ as AGB-I grains and those with $\delta(^{29}{\rm Si}/^{28}{\rm Si}) < -50$\textperthousand\ as AGB-II grains. The AGB-I grains record homogeneous GCE trends, whereas the AGB-II grains record the signatures of sub-Chandrasekhar SN Ia pollution on top of these homogeneous trends. Because the neutron-capture isotopic signatures of AGB-II grains resemble those of AGB-I grains, the parent stars of the two populations likely had similar metallicities and masses, and the SN Ia pollution explains the systematic differences in $\delta(^{29}{\rm Si}/^{28}{\rm Si})$, $\delta(^{46,47}{\rm Ti}/^{48}{\rm Ti})$, and $\delta(^{60}{\rm Ni}/^{58}{\rm Ni})$ between them. 

\begin{table*}[!t]
\caption{Agreement between the magnetic FUNS AGB models during the C-rich phase and the neutron-capture isotopic compositions of MS and Z grains.}
\label{tab:model_grain}
\centering
\begin{tabular}{ccccccccccc}
\hline \hline
$M$ & $Z$ & $T^{\rm TP}_{\rm max}$ & $^{94}$Mo & $^{95}$Mo & $^{97}$Mo & $^{100}$Mo & $^{88}$Sr & $^{137}$Ba & $^{138}$Ba & $^{61,62,64}$Ni \\
$\left[M_\odot\right]$ & & [MK] & (Fig.~\ref{fig:grains_mo2}) & (Fig.~\ref{fig:grains_mo1}) & (Fig.~\ref{fig:grains_mo1}) & (Fig.~\ref{fig:grains_mo2}) & (Fig.~\ref{fig:grains_sr}) & (Fig.~\ref{fig:grains_ba}) & (Fig.~\ref{fig:grains_ba}) & (Fig.~\ref{fig:grains_ni}) \\
\hline
2   & 0.02  & 286 & $\circ$ & $\circ$ & $\circ$ & $\circ$ & $+$ & $\circ$ & $\circ$ & $\circ$ \\
2   & 0.01  & 291 & $+$ & $+$ & $+$ & $+$ & $+$ & $+$ & $+$ & $+$ \\
2   & 0.006 & 294 & $\pm$ & $+$ & $+$ & $+$ & $+$ & $+$ & $+$ & $+$ \\
2   & 0.003 & 298 & $\pm$ & $\pm$ & $\pm$ & $\pm$ & $\pm$ & $+$ & $-$ & $+$ \\
\hline
2.5 & 0.02  & 297 & $\circ$ & $\circ$ & $\circ$ & $\circ$ & $+$ & $\circ$ & $\circ$ & $\circ$ \\
2.5 & 0.01  & 302 & $+$ & $\pm$ & $+$ & $\pm$ & $+$ & $+$ & $+$ & $+$ \\
2.5 & 0.006 & 308 & $+$ & $\pm$ & $+$ & $-$ & $\pm$ & $+$ & $+$ & $+$ \\
2.5 & 0.003 & 321 & $-$ & $-$ & $\pm$ & $-$ & $-$ & $\pm$ & $-$ & $+$ \\
\hline
3  & 0.02  & 309 & $\circ$ & $\circ$ & $\circ$ & $\circ$ & $+$ & $\circ$ & $\circ$ & $\circ$ \\
3  & 0.01  & 321 & $-$ & $-$ & $+$ & $-$ & $\pm$ & $+$ & $+$ & $+$ \\
3  & 0.006 & 336 & $-$ & $-$ & $\pm$ & $-$ & $-$ & $-$ & $-$ & $\pm$ \\
3  & 0.003 & 351 & $-$ & $-$ & $-$ & $-$ & $-$ & $-$ & $-$ & $-$ \\
\hline
\end{tabular}
\tablefoot{The columns refer to $\delta(^{i}{\rm Mo}/^{96}{\rm Mo})$ versus $\delta(^{92}{\rm Mo}/^{96}{\rm Mo})$, $\delta(^{88}{\rm Sr}/^{87}{\rm Sr})$ versus $\delta(^{84}{\rm Sr}/^{87}{\rm Sr})$, $\delta(^{i}{\rm Ba}/^{136}{\rm Ba})$ versus $\delta(^{135}{\rm Ba}/^{136}{\rm Ba})$, and $\delta(^{61,62}{\rm Ni}/^{58}{\rm Ni})$ versus $\delta(^{64}{\rm Ni}/^{58}{\rm Ni})$. $+$: consistent with the grain data; $\circ$: consistent, but the model does not reach the most anomalous grain compositions; $\pm$: consistent except at the end of the C-rich phase; $-$: inconsistent. All models slightly underestimate $^{98}$Mo (Fig.~\ref{fig:grains_mo1}).}
\end{table*}
The neutron-capture isotopes of Mo, Sr, Ba, and Ni constrain the masses and metallicities of the parent stars (Figs.~\ref{fig:grains_mo1}--\ref{fig:grains_ni}, \ref{fig:grains_sr}, and \ref{fig:grains_ba}), as summarized in Table~\ref{tab:model_grain}. 
The Mo isotopes provide the most stringent constraint. The models with $T^{\rm TP}_{\rm max} \gtrsim 320$~MK, that is, the $2.5\,M_\odot$, $Z = 0.003$ model and the $3\,M_\odot$ models with $Z \leq 0.01$ (Table~\ref{tab:stellar_models}), fail to reproduce the grain data (Table~\ref{tab:model_grain}): their $^{94}$Mo production drops sharply (Fig.~\ref{fig:grains_mo2}), whereas $^{95}$Mo, $^{97}$Mo, and $^{100}$Mo are overproduced (Figs.~\ref{fig:grains_mo1} and \ref{fig:grains_mo2}) because of the activation of the branching points at $^{94}$Nb, $^{95}$Zr, and $^{99}$Mo (Sect.~\ref{subsec:mo_data}). The $2.5\,M_\odot$, $Z = 0.006$ model ($T^{\rm TP}_{\rm max} = 308$~MK) is also excluded, because it overproduces $^{100}$Mo toward the end of the C-rich phase (Fig.~\ref{fig:grains_mo2}). The Sr and Ba isotopes independently disfavor the hottest models, the $2.5\,M_\odot$, $Z = 0.003$ model and the $3\,M_\odot$ models with $Z \leq 0.006$, which overproduce $^{88}$Sr (Fig.~\ref{fig:grains_sr}) and $^{137}$Ba (Fig.~\ref{fig:grains_ba}) through the branching points at $^{85}$Kr and $^{86}$Rb and at $^{136}$Cs, respectively (Sect.~\ref{subsec:srba_data}). The $\delta(^{88}{\rm Sr}/^{87}{\rm Sr})$ values also disfavor the $2\,M_\odot$, $Z = 0.003$ model, which overproduces $^{88}$Sr toward the end of the C-rich phase (Fig.~\ref{fig:grains_sr}).

We consider a model to agree with the grain data when the data lie along its predicted trajectories. By this criterion, in contrast to the hottest models, the $2\,M_\odot$ and $2.5\,M_\odot$ models reproduce the Mo, Sr, and Ba isotopic compositions of MS and Z grains down to $Z = 0.006$ and $Z = 0.01$, respectively (Table~\ref{tab:model_grain}). That some of these Mo, Sr, and Ba isotopic data overlap with the predictions for the O-rich phase could simply result from contamination with solar system material, which drags the intrinsic grain compositions toward solar values (Sect.~\ref{subsec:data_selection}). Among the models that satisfy the constraints from all isotope ratios, the most anomalous isotopic compositions of the grains are reached by the $2\,M_\odot$, $Z = 0.006$ model (Table~\ref{tab:model_grain}). The $\delta(^{138}{\rm Ba}/^{136}{\rm Ba})$ values of most MS grains are best reproduced by the models with $Z = 0.01$--0.02~\citep{vescovi20}, whereas the lower-metallicity models predict less negative values owing to their higher neutron-to-seed ratios (Fig.~\ref{fig:grains_ba}). The remaining small offsets, that is, the underestimated $^{98}$Mo (Fig.~\ref{fig:grains_mo1}) and the slightly overestimated $^{137}$Ba/$^{136}$Ba ratios (Fig.~\ref{fig:grains_ba}), most likely reflect uncertainties in the adopted neutron-capture cross sections~\citep[][R. Mucciola, private communication]{liu19,Vescovi2021Univ....7..239V,szanyi25}.

The Ni isotopes are consistent with this picture. The spread of the MS and Z grains in $\delta(^{61}{\rm Ni}/^{58}{\rm Ni})$ and $\delta(^{62}{\rm Ni}/^{58}{\rm Ni})$ versus $\delta(^{64}{\rm Ni}/^{58}{\rm Ni})$ is reproduced by the $2\,M_\odot$ models with different metallicities (Fig.~\ref{fig:grains_ni}). In contrast, $^{60}$Ni is only modestly produced in AGB stars (Sect.~\ref{subsec:ni_data}), and the large $^{60}$Ni excesses of many Z grains instead reflect the SN Ia pollution of the gas from which their parent stars formed~\citep{liu26ni}. Taken together, the neutron-capture isotopes indicate that the parent stars of both MS and Z grains were AGB stars of about 2--2.5\,$M_\odot$ with $T^{\rm TP}_{\rm max} \lesssim 300$~MK and metallicities of $Z \approx 0.006$--0.02 ($\approx 0.3$--$1.1\,Z_\odot$; Sect.~\ref{subsec:mixture}), with most MS grains at $Z \approx 0.01$--0.02, in agreement with \citet{liu26ni}.

The more anomalous Mo and Ni isotopic compositions of Y grains (Figs.~\ref{fig:grains_mo2} and \ref{fig:grains_ni}) point to higher neutron exposures in their parent stars. Their most extreme $^{96}$Mo enrichments, with $[^{92}{\rm Mo}/^{96}{\rm Mo}] \approx -1.5$, are reached only by the models with $Z \leq 0.006$ (Fig.~\ref{fig:grains_mo2}), and the bulk of their $^{64}$Ni excesses, with $\delta(^{64}{\rm Ni}/^{58}{\rm Ni}) \lesssim 4000$\textperthousand, are consistent within uncertainties with the hottest models allowed by the Mo, Sr, and Ba isotopes (Table~\ref{tab:model_grain}), such as the $2\,M_\odot$, $Z = 0.006$ model (Fig.~\ref{fig:grains_ni}). Overall, the isotopic data suggest that the parent stars of Y grains covered the same ranges of mass and metallicity as those of MS and Z grains, but that more of them lay at the low-metallicity end of these ranges ($Z \approx 0.006$, $\approx 0.3\,Z_\odot$). Two Y grains, however, have $\delta(^{64}{\rm Ni}/^{58}{\rm Ni}) \approx 5400$\textperthousand\ (Fig.~\ref{fig:grains_ni}), well beyond the predictions of all the models allowed by the Mo, Sr, and Ba isotopes. Such values are reached only by the $3\,M_\odot$, $Z = 0.003$ model, which is excluded by these isotopes. Because no Mo, Sr, or Ba isotopic data are available for these two Y grains, we cannot test whether they could have come from such hot AGB stars. Future correlated isotopic analyses of more Y grains are needed to test the mass and metallicity range of their parent AGB stars.

Most Z grains are AGB-II grains (Fig.~\ref{fig:si_pgd}a). The large $^{30}$Si excesses of many AGB-II grains, however, cannot be produced by the sub-Chandrasekhar SNe Ia. They instead require an additional $^{30}$Si-rich source. We next test whether the $^{30}$Si excesses of Y and Z grains could have been produced in their parent AGB stars without violating the constraints from their other neutron-capture isotopic signatures.

Figure~\ref{fig:grains_ni_sr_mo_ba_si} show that many Y and Z grains have $\Delta^{30}{\rm Si}_{28}$ values of 100--300\textperthousand, and a few Z grains reach about 500\textperthousand. In contrast, the models allowed by the Mo, Sr, Ba, and Ni isotopes (Table~\ref{tab:model_grain}) predict $\Delta^{30}{\rm Si}_{28} \lesssim 80$\textperthousand\ during the C-rich phase. Because $^{30}$Si is mainly produced when the \nean~source is activated (Sect.~\ref{subsec:siti}), only the hottest models, that is, the $2.5\,M_\odot$, $Z = 0.003$ model and the $3\,M_\odot$ models with $Z \leq 0.006$, reach $\Delta^{30}{\rm Si}_{28}$ values of 200--400\textperthousand, comparable to the largest values observed in Y and Z grains. These models, however, are excluded as the parent stars of all three groups of grains by multiple isotopic constraints (Table~\ref{tab:model_grain}). Figure~\ref{fig:grains_ni_sr_mo_ba_si} show this directly: at the $\Delta^{30}{\rm Si}_{28}$ values of the most $^{30}$Si-rich grains, these models predict much higher $\delta(^{88}{\rm Sr}/^{87}{\rm Sr})$, $\delta(^{95}{\rm Mo}/^{96}{\rm Mo})$, and $\delta(^{137}{\rm Ba}/^{136}{\rm Ba})$ values than observed. All these discrepancies have the same origin as discussed above: the high $T^{\rm TP}_{\rm max}$ of these models efficiently activates the \nean~source, and the resulting high neutron densities open the branching points at $^{94}$Nb, $^{95}$Zr, and $^{99}$Mo (Sect.~\ref{subsec:mo_data}) and at $^{85}$Kr, $^{86}$Rb, and $^{136}$Cs (Sect.~\ref{subsec:srba_data}). The predictions for any single branching point may be uncertain because of uncertainties in the nuclear inputs, but the consistent evidence from these independent branching points shows that the \nean~source must have operated only weakly in the parent stars of the grains. Because $^{30}$Si is produced by the same neutron source, the models in which this source operates only weakly cannot produce the large $^{30}$Si excesses of the grains. Neutron captures in the parent AGB stars therefore cannot simultaneously explain the large $^{30}$Si excesses of Y and Z grains and their other neutron-capture isotopic signatures. This supports the conclusion of \citet{liu26ni} that the $^{30}$Si excesses of the AGB-II grains, which include most Z grains and likely some of the Y grains, were inherited from an additional $^{30}$Si-rich source that polluted the gas from which their parent stars formed.

\begin{figure}[!t]
  \resizebox{\hsize}{!}{\includegraphics{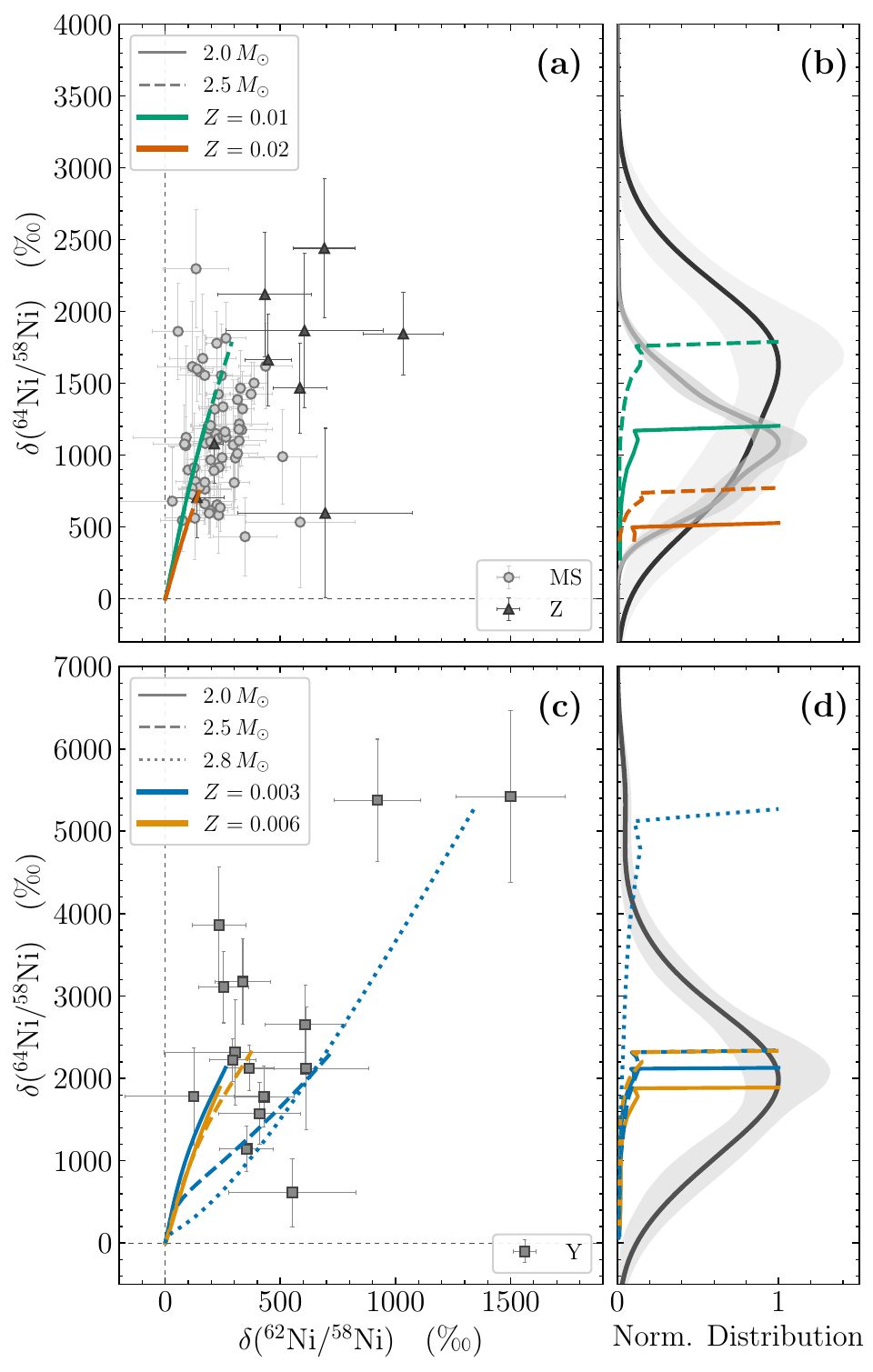}}  
  \caption{Comparison of the $^{64}$Ni/$^{58}$Ni and $^{62}$Ni/$^{58}$Ni isotopic compositions of presolar SiC grains with our magnetic FUNS AGB model predictions. Panels (a) and (c) show $\delta(^{64}{\rm Ni}/^{58}{\rm Ni})$ versus $\delta(^{62}{\rm Ni}/^{58}{\rm Ni})$ for MS and Z grains (top) and Y grains (bottom), compared with the evolutionary tracks of selected models. Panels (b) and (d) show the corresponding peak-normalized probability density functions of $\delta(^{64}{\rm Ni}/^{58}{\rm Ni})$ for the grain populations, computed via kernel density estimation (KDE) with $1\sigma$ bootstrap uncertainties, compared with the mass-weighted distributions predicted by the models during the C-rich phase (${\rm C/O} > 1$).}
  \label{fig:grains_ni_pdf}
\end{figure}
Since the new Ni isotopic data are largely free of terrestrial contamination and reflect intrinsic stellar signatures, we can further compare the grain distributions with the predictions of our allowed models to constrain uncertain stellar parameters, such as the mass-loss rate and the TDU efficiency. Figure~\ref{fig:grains_ni_pdf} shows $\delta(^{64}{\rm Ni}/^{58}{\rm Ni})$ versus $\delta(^{62}{\rm Ni}/^{58}{\rm Ni})$ for MS and Z grains and Y grains, together with the corresponding peak-normalized $\delta(^{64}{\rm Ni}/^{58}{\rm Ni})$ probability density functions compared with the mass-weighted model distributions during the C-rich phase (${\rm C/O} > 1$), when SiC grains are expected to condensed~\citep[e.g.,][]{Lodders1995Metic..30..661L}.

Because our updated mass-loss prescription yields lower mass-loss rates before the superwind phase (Sect.~\ref{sec:models_results}), the erosion of the envelope is delayed, allowing the stars to undergo more TPs and retain a larger envelope mass at the time of the last TDU ($\approx 0.7$--$1.1\,M_\odot$). Once TDU ceases, the surface isotopic composition is frozen, and the remaining envelope is rapidly expelled during the final superwind~\citep[e.g.,][]{vassiliadis93}. Consequently, our models predict that the majority of presolar SiC grains condense after the final TDU episode, during this final mass-ejection phase. In Figs.~\ref{fig:grains_ni_pdf}b and~\ref{fig:grains_ni_pdf}d, this causes the mass-weighted model distributions to be heavily skewed toward the final TDU composition, producing a sharp peak at the end of each evolutionary track.

Consistent with our analysis above, the $\delta(^{64}{\rm Ni}/^{58}{\rm Ni})$ distributions of MS and Z grains are well reproduced and bracketed by the $2$--$2.5\,M_\odot$ models with near-solar metallicities ($Z = 0.01$--$0.02$; Fig.~\ref{fig:grains_ni_pdf}b). In contrast, the Y grain distribution is shifted to higher $\delta(^{64}{\rm Ni}/^{58}{\rm Ni})$ values and falls squarely within the range covered by lower-metallicity models ($Z = 0.003$--$0.006$; Fig.~\ref{fig:grains_ni_pdf}d), whose final mass-weighted peaks align closely with the observed peak of the Y grain population. As noted earlier, two Y grains exhibit extreme $^{64}$Ni excesses ($\delta(^{64}{\rm Ni}/^{58}{\rm Ni}) \approx 5400$\textperthousand), which require a more efficient activation of the \nean~neutron source. To test this, we computed an additional model with $M = 2.8\,M_\odot$ and $Z = 0.003$; as shown in Figs.~\ref{fig:grains_ni_pdf}c and~\ref{fig:grains_ni_pdf}d, its final composition reproduces these two extreme Y grains very well. Overall, the close agreement between the mass-weighted model peaks and the observed grain distributions confirms that the combination of TDU efficiency and updated mass-loss prescription in our magnetic FUNS models is consistent with the presolar SiC data, supporting a scenario in which most grains form during the final ejection of the stellar envelope after the last TDU.
\section{Conclusions}\label{sec:conclusions}
We have presented new magnetic FUNS AGB models of 2--3~$M_\odot$ and $Z = 0.003$--0.02 with updated mass loss and nuclear inputs and compared their predictions with the Si, Ti, Ni, Sr, Mo, and Ba isotopic compositions of MS, Y, and Z grains. Theoretical FUNS AGB yields and surface compositions are available on the MARTINI platform. The revised mass-loss prescription, based on non-linear pulsation periods, delays the onset of the superwind, so that the stars experience more TPs and reach higher core masses and $T^{\rm TP}_{\rm max}$. Together with the direct \nean~rate, this strengthens the \nean~source in the 2.5 and 3~$M_\odot$ models, whereas the $2\,M_\odot$ models are barely affected (Sect.~\ref{sec:models_results}). Because the nucleosynthesis is computed with a fully coupled network, models with $T^{\rm TP}_{\rm max} \lesssim 300$~MK produce $^{94}$Mo, which resolves its underproduction in earlier post-processing calculations, whereas above $\approx 320$~MK $^{94}$Mo is destroyed. This makes $^{94}$Mo a sensitive thermometer for the TPs (Sect.~\ref{subsec:mo_data}).

The grain data show that the three groups of grains, especially MS and Z grains, have similar Ti, Ni, Sr, Mo, and Ba isotopic compositions within uncertainties, except for $\delta(^{29}{\rm Si}/^{28}{\rm Si})$, $\Delta^{30}{\rm Si}_{28}$, $\delta(^{46,47}{\rm Ti}/^{48}{\rm Ti})$, and $\delta(^{60}{\rm Ni}/^{58}{\rm Ni})$ (Sect.~\ref{subsec:parent_stars}). The different $\delta(^{29}{\rm Si}/^{28}{\rm Si})$, $\delta(^{46,47}{\rm Ti}/^{48}{\rm Ti})$, and $\delta(^{60}{\rm Ni}/^{58}{\rm Ni})$ values of Y and Z grains compared with MS grains most likely reflect the sub-Chandrasekhar-mass SNe Ia pollution of the gas from which their parent stars formed~\citep{liu26ni}, rather than lower metallicities. Moreover, because the GCE trend of $^{50}$Ti is uncertain, Y and Z grains do not necessarily have larger $^{50}$Ti excesses than MS grains (Sect.~\ref{subsec:siti}). In turn, MS and Z grains are similar in their neutron-capture isotopic signatures, whereas Y grains show more anomalous Mo and Ni isotopic compositions.

Accordingly, the comparison with our models points to similar parent stars for MS and Z grains. Their Ni, Sr, Mo, and Ba isotopic compositions are all reproduced by the 2 and 2.5~$M_\odot$ models down to $Z = 0.006$ and 0.01, respectively, in which $T^{\rm TP}_{\rm max} \lesssim 300$~MK and the \nean~source is only marginally activated, and the $\delta(^{138}{\rm Ba}/^{136}{\rm Ba})$ values of most MS grains are best matched at $Z \approx 0.01$--0.02 ($\approx 0.5$--$1.1\,Z_\odot$). The parent stars of both groups were therefore AGB stars of about 2--2.5~$M_\odot$ with $Z \approx 0.006$--0.02 ($\approx 0.3$--$1.1\,Z_\odot$), in line with~\citet{liu26ni}. Hotter models are excluded by several independent branching points: those at $^{94}$Nb, $^{95}$Zr, and $^{99}$Mo, which control the Mo isotopes (Sect.~\ref{subsec:mo_data}); those at $^{85}$Kr and $^{86}$Rb, which control $^{88}$Sr; and that at $^{136}$Cs, which controls $^{137}$Ba (Sect.~\ref{subsec:srba_data}). Although the prediction for any single branching point may be affected by nuclear uncertainties, their agreement consistently requires a marginally activated \nean~source. Within these constraints, the more anomalous Mo and Ni isotopic compositions of Y grains point to higher neutron exposures. Their most extreme $^{96}$Mo enrichments and the bulk of their $^{64}$Ni excesses are reached only by the $2\,M_\odot$, $Z = 0.006$ model, so that the parent stars of Y grains covered the same range as those of MS and Z grains, but more of them lay at its low-metallicity end ($Z \approx 0.006$, $\approx 0.3\,Z_\odot$).

The weak \nean~source also limits the production of $^{30}$Si in the parent stars. The allowed models predict $\Delta^{30}{\rm Si}_{28} \lesssim 80$\textperthousand, whereas many Y and Z grains have 100--300\textperthousand\ and some up to $\approx 500$\textperthousand, values reached only by the excluded hottest models. The $^{30}$Si excesses of the AGB-II grains, which include most Z grains and likely some Y grains, were therefore inherited from an additional $^{30}$Si-rich source that polluted the gas from which their parent stars formed, as proposed by~\citet{liu26ni}. Together with the SN Ia signatures in $\delta(^{29}{\rm Si}/^{28}{\rm Si})$, $\delta(^{46,47}{\rm Ti}/^{48}{\rm Ti})$, and $\delta(^{60}{\rm Ni}/^{58}{\rm Ni})$, this indicates that the Si, Ti, and Ni isotopic differences between most Y and Z grains and MS grains record localized pollution of the gas from which their parent stars formed, rather than differences in the masses and metallicities of the parent stars.

Furthermore, by comparing the contamination-suppressed grain distributions with the mass-weighted C-rich predictions of our models in $\delta(^{64}{\rm Ni}/^{58}{\rm Ni})$, we confirmed that the combination of TDU efficiency and our updated mass-loss prescription is in good agreement with the data. The models predict that most SiC grains condense during the final envelope ejection after the last TDU, so that the mass-weighted distributions peak at the final envelope compositions. These predicted peaks coincide with the observed peak of MS and Z grains for $Z = 0.01$--$0.02$ and with that of Y grains for $Z = 0.003$--$0.006$ (Fig.~\ref{fig:grains_ni_pdf}), which together explain the observed grain distributions. One open question remains: the two Y grains with $\delta(^{64}{\rm Ni}/^{58}{\rm Ni}) \approx 5400$\textperthousand\ can be reproduced by an additional $2.8\,M_\odot$, $Z = 0.003$ model with stronger \nean~activation, but such hot stars are disfavored by the Mo, Sr, and Ba constraints of the bulk population. Correlated Mo, Sr, and Ba analyses of these extreme Y grains are therefore needed to test their origin.

\begin{acknowledgements}
D.V and L.P acknowledge support from the project ``ASTRA: Across Space and Time: Relics \& Archaeology'' (P.I. M. Marconi) funded by INAF-Instituto Nazionale di Astrofisica. S.C. acknowledges founding from INAF MiniGrants RSN2 2024 (1.05.24.07.02). N.L. acknowledges support from NASA through grants 80NSSC23K1034 and 80NSSC24K0132.
Generative AI tools (ChatGPT, Gemini) were used for language editing and refinement. The authors take full responsibility for the final manuscript. 
\end{acknowledgements}

%
\bibliographystyle{aa} 
\bibliography{biblio} 

\begin{appendix}
\onecolumn
\section{Sr and Ba isotopic compositions}\label{app:srba}
\begin{figure*}[h!]
  \centering
  \includegraphics[width=17cm]{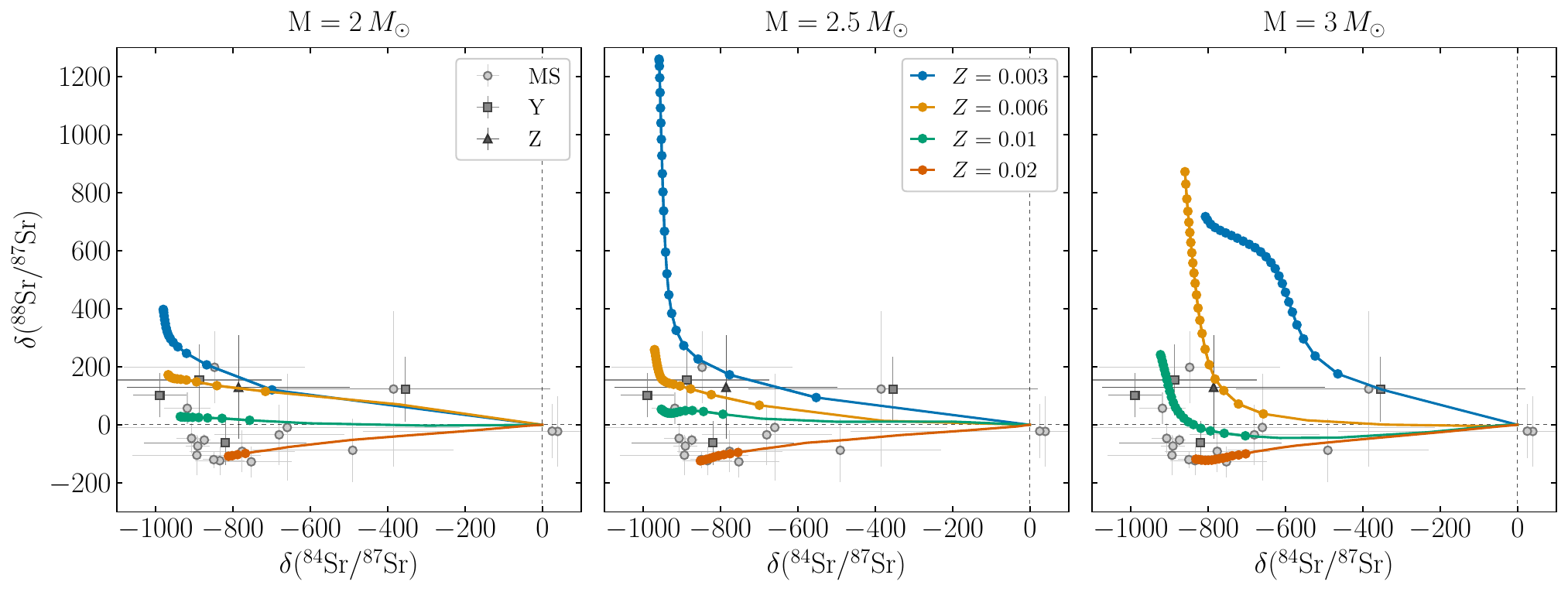}
  \caption{Same as Fig.~\ref{fig:grains_mo1}, but showing $^{84}$Sr, $^{87}$Sr, and $^{88}$Sr isotopic compositions of presolar SiC grains compared with model predictions. Isotopic values are expressed in $\delta$-notation relative to $^{87}$Sr.} 
  \label{fig:grains_sr}
\end{figure*}

\begin{figure*}[h!]
  \centering
  \includegraphics[width=17cm]{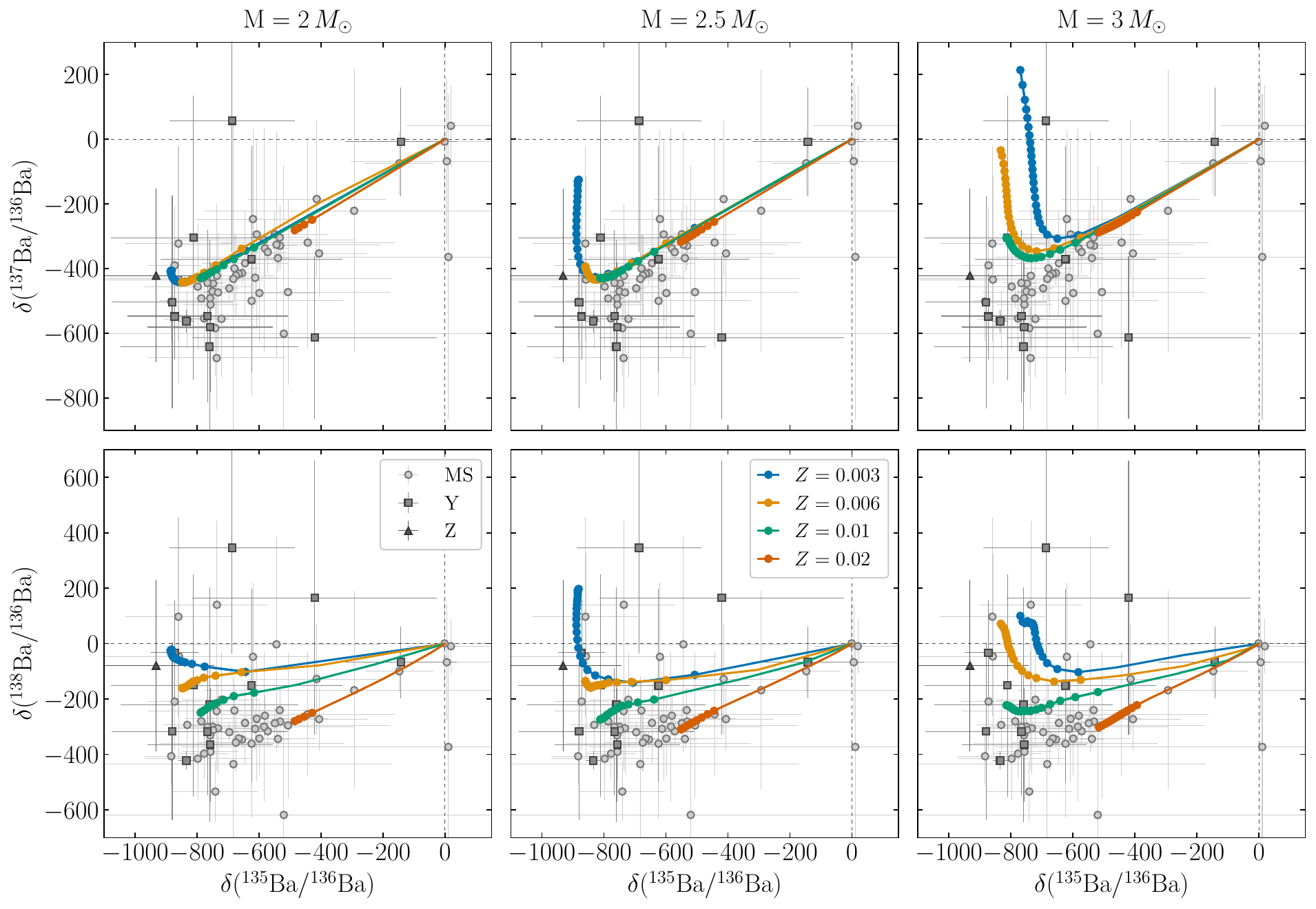}
  \caption{Same as Fig.~\ref{fig:grains_mo1}, but showing $^{134}$Ba, $^{135}$Ba, $^{137}$Ba, and $^{138}$Ba isotopic compositions of presolar SiC grains compared with model predictions. Isotopic values are expressed in $\delta$-notation relative to $^{136}$Ba.} 
  \label{fig:grains_ba}
\end{figure*}

Figures~\ref{fig:grains_sr} and \ref{fig:grains_ba} compare the Sr and Ba isotopic compositions of MS, Y, and Z grains with the predictions of the magnetic FUNS AGB models (Sect.~\ref{subsec:srba_data}).
\twocolumn

\end{appendix}
\end{document}

%% file: grains_mo_flow.tex
\begin{tikzpicture}[x=0.80cm, y=0.80cm, font=\scriptsize,
  iso/.style={minimum size=0.6cm, inner sep=0pt, align=center, draw=black!70},
  stable/.style={iso, fill=black!10},
  radio/.style={iso, densely dashed, fill=white},
  branch/.style={iso, draw=BurntOrange, very thick, fill=BurntOrange!18},
  arr/.style={-{Stealth[length=1.4mm,width=1.2mm]}, semithick},
  ng/.style={arr, black!85},
  ngb/.style={arr, BurntOrange, thick},
  bm/.style={arr, RoyalBlue}]
\def\hlf{\fontsize{4.6}{4.6}\selectfont}
\node[stable] (Zr90) at (50,40) {$^{90}$Zr};
\node[stable] (Zr91) at (51,40) {$^{91}$Zr};
\node[stable] (Zr92) at (52,40) {$^{92}$Zr};
\node[radio]  (Zr93) at (53,40) {$^{93}$Zr\\[-1pt]{\hlf 1.6 Myr}};
\node[stable] (Zr94) at (54,40) {$^{94}$Zr};
\node[branch] (Zr95) at (55,40) {$^{95}$Zr\\[-1pt]{\hlf 64 d}};
\node[stable] (Zr96) at (56,40) {$^{96}$Zr};
\node[radio]  (Zr97) at (57,40) {$^{97}$Zr\\[-1pt]{\hlf 17 h}};
\node[stable] (Nb93) at (52,41) {$^{93}$Nb};
\node[branch] (Nb94) at (53,41) {$^{94}$Nb\\[-1pt]{\hlf 20 kyr}};
\node[radio]  (Nb95) at (54,41) {$^{95}$Nb\\[-1pt]{\hlf 35 d}};
\node[radio]  (Nb97) at (56,41) {$^{97}$Nb\\[-1pt]{\hlf 72 min}};
\node[stable] (Mo92) at (50,42) {$^{92}$Mo};
\node[radio]  (Mo93) at (51,42) {$^{93}$Mo\\[-1pt]{\hlf 4 kyr}};
\node[stable] (Mo94) at (52,42) {$^{94}$Mo};
\node[stable] (Mo95) at (53,42) {$^{95}$Mo};
\node[stable] (Mo96) at (54,42) {$^{96}$Mo};
\node[stable] (Mo97) at (55,42) {$^{97}$Mo};
\node[stable] (Mo98) at (56,42) {$^{98}$Mo};
\node[branch] (Mo99) at (57,42) {$^{99}$Mo\\[-1pt]{\hlf 66 h}};
\node[stable] (Mo100) at (58,42) {$^{100}$Mo};
\node[radio]  (Tc99) at (56,43) {$^{99}$Tc\\[-1pt]{\hlf 0.2 Myr}};
\foreach \el/\z in {Zr/40, Nb/41, Mo/42, Tc/43} \node[anchor=east] at (49.55,\z) {\el};
\foreach \n in {50,...,58} \node at (\n,43.62) {\fontsize{5.5}{5.5}\selectfont $N=\n$};
\foreach \a/\b in {Zr90/Zr91, Zr91/Zr92, Zr92/Zr93, Zr93/Zr94, Zr94/Zr95, Zr96/Zr97, Nb93/Nb94, Mo92/Mo93, Mo93/Mo94, Mo94/Mo95, Mo95/Mo96, Mo96/Mo97, Mo97/Mo98, Mo98/Mo99}
  \draw[ng] (\a.east) -- (\b.west);
\foreach \a/\b in {Zr95/Zr96, Nb94/Nb95, Mo99/Mo100}
  \draw[ngb] (\a.east) -- (\b.west);
\foreach \a/\b in {Zr95/Nb95, Nb95/Mo95, Nb94/Mo94, Zr97/Nb97, Nb97/Mo97, Mo99/Tc99}
  \draw[bm] (\a.north west) -- (\b.south east);
\draw[bm, densely dashed] (Zr93.north west) -- (Nb93.south east);
\begin{scope}[shift={(49.2,38.95)}]
  \draw[ng]  (0,0) -- +(0.5,0) node[right, black] {$(n,\gamma)$};
  \draw[bm]  (2.0,-0.18) -- +(0.36,0.36) node[right, black, yshift=-0.18cm] {$\beta^-$ decay};
  \draw[ngb] (4.4,0) -- +(0.5,0) node[right, black] {$(n,\gamma)$ on branching point};
  \node[stable, minimum size=0.28cm] at (0.25,-0.5) {}; \node[right] at (0.45,-0.5) {stable};
  \node[radio,  minimum size=0.28cm] at (2.18,-0.5) {}; \node[right] at (2.38,-0.5) {radioactive};
  \node[branch, minimum size=0.28cm] at (4.65,-0.5) {}; \node[right] at (4.85,-0.5) {branching point};
\end{scope}
\end{tikzpicture}